\documentclass{SciPost}

\hypersetup{
    colorlinks,
    linkcolor={red!50!black},
    citecolor={blue!50!black},
    urlcolor={blue!80!black}
}

\usepackage[bitstream-charter]{mathdesign}
\DeclareSymbolFont{usualmathcal}{OMS}{cmsy}{m}{n}
\DeclareSymbolFontAlphabet{\mathcal}{usualmathcal}

\fancypagestyle{SPstyle}{
\fancyhf{}
\lhead{\colorbox{scipostblue}{\bf \color{white} ~SciPost Physics }}
\rhead{{\bf \color{scipostdeepblue} ~Submission }}

\fancyfoot[C]{\textbf{\thepage}}
}

\usepackage{multirow}

\usepackage{color}
\definecolor{royalblue}{rgb}{0.25,0.41,1}

\usepackage{amsthm}

\usepackage{makecell}

\begin{document}

\pagestyle{SPstyle}

\begin{center}{\Large \textbf{\color{scipostdeepblue}{
Codimension-one defects from Abelian condensation\\ in 3+1D $\mathbb Z_2$ gauge theory
}}}\end{center}

\begin{center}\textbf{
Dan Sehayek\textsuperscript{1$\star$},
Yabo Li\textsuperscript{2,3} and
Nathanan Tantivasadakarn\textsuperscript{4}
}\end{center}

\begin{center}
{\bf 1} Department of Physics, University of California, Santa Barbara, CA 93106, USA
\\
{\bf 2} Department of Physics and Astronomy, Purdue University, West Lafayette, IN, 47907, USA
\\
{\bf 3} Center for Quantum Phenomena, Department of Physics, New York University, 726 Broadway, New York, NY 10003, USA
\\
{\bf 4} C. N. Yang Institute for Theoretical Physics, Stony Brook University, Stony Brook, NY 11794, USA
\\[\baselineskip]
$\star$ \href{mailto:dsehayek@ucsb.edu}{\small dsehayek@ucsb.edu}
\end{center}

\section*{\color{scipostdeepblue}{Abstract}}
\begingroup
\emergencystretch=2em
\textbf{\boldmath{%
 Condensation defects in topological phases describe submanifolds along which anyons condense and may be non-invertible. While the classification and fusion rules of codimension-1 topological defects in 2+1d finite group gauge theories are known, the corresponding results in 3+1d gauge theories is much less tractable, since they may host arbitrary 2+1d topological orders. In this paper, we analyze the class of non-invertible codimension-1 defects of the 3+1d $\mathbb{Z}_2$ gauge theory that can host deconfined Abelian excitations. We derive their fusion rules with the elementary electric- and magnetic-condensation defects and provide a general algorithm for computing their fusion rules using their $K$-matrix Chern-Simons field theory description, which computes any possibly decoupled 2+1d topological quantum field theory (TQFT). We also point out their relation to exfoliation in foliated fracton orders. 
}}

\vspace{\baselineskip}



\vspace{10pt}
\noindent\rule{\textwidth}{1pt}
\tableofcontents
\noindent\rule{\textwidth}{1pt}
\vspace{10pt}


\section{Introduction}
\label{sec:intro}

Generalized symmetries provide a powerful organizing principle for phases of matter \cite{McGreevy:2022oyu,Bhardwaj:2023kri,Pace:2026kgh,Chen:2025GeneralizedLandau,Cordova2022,Luo2024}. They are implemented by topological defects, which can have non-zero codimension with respect to the number of spatial dimensions (\textit{higher-form} symmetries) and can have fusion rules beyond those of a group (\textit{non-invertible} symmetries). Phases of matter may be characterized by these defects or by the excitations that they describe. For example, the $\mathbb{Z}_2$ symmetry line of the Ising ferromagnet corresponds to a topological defect which is a domain wall, while the higher-form symmetry lines and surfaces of the 3+1d toric code \cite{Kitaev:1997wr,Hamma:2004ud} describe worldlines of electric charges and worldsheets of magnetic flux loops.

Such excitations play an essential role in characterizing, probing and motivating novel phases of matter. For example, phases and phase transitions may be characterized by the proliferation or confinement of these excitations \cite{Kosterlitz:1973xp,Fradkin:1978dv,Somoza:2020jkq}, gapped boundaries of topological orders may be classified according to the anyons which are condensed \cite{Kitaev:2011dxc,Yoshida:2017boundaries,Hsin:2023ooo,Zhao:2023strings,Ji:2023boundaries,Luo:2023boundaries}, decorating domain walls with symmetry-protected topological phases (SPTs) or conformal field theories (CFTs) can be used to construct higher dimensional SPTs \cite{Chen:2014zvm} or CFTs \cite{Moharramipour:2023dmh}, the famous deconfined quantum critical point separating the N\'eel and valence bond solid phases is characterized by vortices which transform projectively under $SO(3)$ \cite{Wang:2017txt,PhysRevB.70.220403,PhysRevLett.115.267203}, and phases may be distinguished by the braiding statistics of their gauged counterparts \cite{Levin:2012gu,Wang:2014xba}. 

One class of non-invertible defects, which are interesting from the perspective of both probing and constructing novel phases, is the class of \textit{condensation defects} \cite{Roumpedakis:2022aik,Choi:2022zal}, which have recently also played an essential role in constructing non-invertible symmetries in axion effective field theories and the Standard Model \cite{Cordova:2022ieu,Choi:2022jqy,Choi:2022fgx}. In the toric code, this defect describes a $\textit{Cheshire string}$ excitation \cite{Else:2017yqj,Tantivasadakarn:2023zov}, on which anyons are condensed. In \cite{Roumpedakis:2022aik}, Roumpedakis, Seifnashri, and Shao develop a systematic construction of non-invertible defects in 2+1d gauge theories.  Importantly, they find that their fusion rules depend on the topology of the defect itself. Said differently, the fusion coefficients are partition functions of 1+1d gauge theories evaluated on the manifold corresponding to the defect.

This motivates a natural question in one higher dimension: what codimension-1 condensation defects can 3+1d topological phases support? Condensation defects in 3+1d theories, including free Maxwell theory, finite group gauge theories, non-Abelian gauge theories with orthogonal gauge groups and supersymmetric theories, have been considered \cite{Choi:2022zal,CordovaCostaHsin:2025,CordovaCostaHsin:2024condensation,Else:2017yqj}, and are closely related to gapped boundaries of such theories~\cite{Wang2018,Zhao:2023strings,CordovaCostaHsin:2025,Ji:2023boundaries,Luo:2023boundaries,Bhardwaj25}. For the case of the 2+1d $\mathbb{Z}_2$ toric code, the full set of possible defects and their fusion rules were derived in \cite{Roumpedakis:2022aik}. Such defects include strings on which electric and magnetic point excitations are condensed, and have natural generalizations in the 3+1d $\mathbb{Z}_2$ toric code as surfaces on which electric point and magnetic string excitations are condensed. We will refer to such defects as $S_e$ and $S_m$, respectively. On the other hand, since 2+1d condensation defects can also support their own topological order, there already exists an infinite number of possibilities for codimension-1 condensation defects in the simplest 3+1d topological order: the $\mathbb{Z}_2$ toric code~\cite{Hamma:2004ud}. Thus, obtaining the full classification and fusion rules of such defects almost seem intractable.

In this work, we restrict our study to a class of such 2+1d defects which only admits deconfined Abelian excitations (in addition to $S_e$ and $S_m$), and provide an algorithm for computing their fusion rules. The ``Abelian" nature of the defects allows us to explicitly write down the action of these defects in terms of $K$-matrix Chern-Simons field theories of 2+1d Abelian topological orders~\cite{Wen:1995qn,Lu:2013jqa,Wang:2020nmz} coupled to the 3+1d bulk.

The problem of computing their fusion rules is then a problem of block-diagonalizing the corresponding $K$-matrix in terms of decoupled TQFTs and a residual defect using the appropriate change of variables. Using the results of \cite{Wall1963,Delmastro:2019vnj,Wang:2020nmz,Ma:2020svo} on the decomposition of Abelian anyon theories, we present an algorithm for identifying the $GL(\dim K,\mathbb{Z})$ transformation $W$ that accomplishes this task, such that 
\begin{equation}
    W K_\text{fused}W^T=K_\text{dec}\oplus K_\text{res},
    \quad \text{ where } \quad W\in GL(\dim K_\text{fused},\mathbb{Z}).
\end{equation}
where the anyons of $K_\text{dec}$ braid trivially with the endpoints of magnetic string excitations from the left and right of the fused defects (up to deconfined dressing anyons which preserve $\pi$-statistics with bulk electric excitations, as we will elaborate). The presentation of this algorithm is followed by several explicit examples, which are summarized in the beginning of Section \ref{sec:fusion}.

We remark that the calculations of these fusions are also highly relevant to fracton order, whose gapped and gapless realizations contain excitations with strictly or subdimensionally restricted mobility \cite{Chamon:2005,Haah:2011,Vijay:2015,Vijay:2016,Nandkishore:2019,Pretko:2020,Gromov:2024}.  Coupled-layer and condensation constructions provide a particularly close antecedent to the present setting \cite{Ma:2017}. Networks of codimension-one defects in a stratified $3+1$-dimensional TQFT can impose the restricted mobility characteristic of fractonic excitations, providing a broad defect-network construction of fracton phases \cite{Aasen:2020nwm}.  For a periodic array of parallel defects, their fusion has a direct renormalization-group interpretation: when a bounded block of layers fuses into the same residual block together with a decoupled $2+1$-dimensional topological order, and this factorization is implemented locally throughout the array, the decoupled (``exfoliated") order is a resource layer.  Such local stable-equivalence relations are the essential data underlying foliated fracton order \cite{ShirleyFoliated18,Slagle:2018djb,Shirley:2019hcl,Hsin21Foliated}. Our $K$-matrix fusion algorithm therefore can supply physical field theory realizations of Abelian foliated fracton orders~\cite{shirley2026algebraic}.  The hybrid toric-code layers~\cite{HybridFracton} obtained by foliating the $S_{(\mathbb{Z}_4,\mathbb{Z}_2)}$ defect provide a motivating example.

The outline for this paper is as follows. In Section \ref{sec:defects}, we first review the field theory representations of $S_e$ ($S_m$), and show that the resulting equations of motion are consistent with the condensation and confinement of $e$ ($m$) and $m$ ($e$), respectively. Using this preliminary discussion and the $K$-matrix formalism described in \cite{Lu:2013jqa}, we then derive the field theories of non-invertible condensation defects from condensing order-2 bosons of gauged SETs with bulk electric charges. We also illustrate why deriving the field theories is easier using the \textit{twisted} form of the $K$-matrix for the gauged SET, in which the charge vectors of the order-2 bosons are identified by unit vectors. In Section \ref{sec:fusion}, we present our algorithm for identifying the decoupled partition functions that arise from fusing these gauged SET defects, and include explicit examples using the defects summarized in Table \ref{tab:transparent-defects}. We also derive the generic rule for the fusion of a transparent gauged SET defect with $S_e$ and $S_m$, as well as the fusion of $S_e$ and $S_m$ with the type-II SPT defect. In Appendix $\ref{app:condensation-details}$, we review the duality chain of Abelian-Higgs models and BF theory to provide more clarification and insight to the discussion of $S_e$ and $S_m$ in Section \ref{sec:defects}, and verify that our findings are consistent with the loop operators of the toric code lattice model. In Appendix $\ref{app:algorithm}$, we review and prove the necessary conditions required to construct a decoupled theory from an anyon (or a pair of anyons) in the fusion of defects. 

\section{Condensation defects} \label{sec:defects}

In this section, we classify and identify the field theory representations of codimension-1 condensation defects of the 3+1d $\mathbb{Z}_2$ toric code, which is described by a topological BF theory,
\begin{equation}
    S_\text{BF}=\frac{2}{2\pi}\int_{\mathcal{M}^4}b\wedge da,
\label{eq:SBF}
\end{equation}
where $\mathcal{M}^4$ is a 4-dimensional spacetime manifold, $b$ is a $U(1)$ 2-form gauge field which couples to magnetic string excitations, $a$ is a $U(1)$ 1-form gauge field which couples to electric point excitations, and magnetic strings have $\pi$-braiding statistics with electric charges. Throughout this note, we will generally refer to a single magnetic string and electric particle as $m_\text{3D}$ and $e_\text{3D}$, respectively, with superscripts to distinguish between multiple toric codes if necessary.

In addition to the electric and magnetic condensation defects $S_e$ and $S_m$, we will roughly classify the defects of interest in this paper  into two types:
\begin{enumerate}
    \item Defects that are transparent to the electric point excitation $e_\text{3D}$, by which we mean that $e_\text{3D}$ may pass through the defect from either side as the same bulk charge. Note that this does not imply that the defect is invertible. We call such defects \emph{transparent} for brevity. Examples we consider in this paper are summarized in in Table \ref{tab:transparent-defects}.
    
    In general (regardless of whether the defect hosts Abelian or non-Abelian anyons) all such defects can be obtained from gauging $\mathbb{Z}_2$ 2+1d SETs embedded in a 3+1d bulk with $\mathbb{Z}_2$ symmetry~\cite{Ji:2023boundaries} (with the exception of $S_e$ which comes from gauging a $\mathbb Z_2$ symmetry broken state). For our case of interest, where the defects only hosts Abelian anyons, we restrict to SETs which are Abelian topological orders, and where the global $\mathbb{Z}_2$ symmetry acts only through symmetry fractionalization, and does not permute anyon types \cite{Lu:2013jqa,Barkeshli:2014cna}.
\item All other defects will be called \emph{non-transparent}. These defects can be constructed by condensing the left and right bulk charges with distinct order-2 surface bosons.  An example we describe in detail is the so-called the ``type-II SPT defect" in Section \ref{sec:type-ii-defect}.
\end{enumerate}

In Section \ref{sec:SeSm}, we begin by reviewing the defects $S_e$ and $S_m$ familiar from the 2+1d case, on which electric point excitations $e_\text{3D}$ and magnetic string excitations $m_\text{3D}$ are condensed, respectively (see Table \ref{tab:elementary-condensation-defects}). Then, in Section \ref{sec:transparent-gauged-SET-defects}, we identify various examples of non-invertible condensation defects constructed from gauged SETs, for which $e_\text{3D}$ is transparent, where the global symmetry enrichment is $\mathbb{Z}_2$. In particular, we consider the $\mathbb{Z}_2$ symmetry-enriched toric code, double semion topological order and chiral semion topological order (bosonic Laughlin state at filling fraction $\nu=1/2$), from which gauging yields $S_{(\mathbb{Z}_4,\mathbb{Z}_2)}$, $S_{e^2m^2}$ and $S_{U(1)_8}$ in Table \ref{tab:transparent-defects}. Using the $\mathbb{Z}_2$ symmetry-enriched toric code, we also identify an example of a non-transparent non-invertible defect in Section \ref{sec:type-ii-defect}, which we refer to as the type-II SPT defect. Finally, in Section \ref{sec:twisting}, we define the \textit{twisted} form of the $K$-matrices for gauged SETs, and illustrate why such a form is generally more convenient for determining the field theory representations of the corresponding condensation defects.

\subsection{$S_e$ and $S_m$} \label{sec:SeSm}

\begin{table}[h!]
\centering
\small
\renewcommand{\arraystretch}{1.3}
\begin{tabular}{p{0.14\textwidth}p{0.19\textwidth}p{0.25\textwidth}p{0.28\textwidth}}
\hline
\textbf{Name} &
\textbf{Bulk condensate} &
\textbf{Defect condition} &
\textbf{Defect action} \\
\hline
$S_e$ &
$e_{\mathrm{3D}}$ particle &
$a|_{M^3}=d\Phi$; an electric Wilson line may end on the defect &
$\displaystyle
\frac{2}{2\pi}\int_{M^3}C\wedge(a-d\Phi)$ \\

$S_m$ &
$m_{\mathrm{3D}}$ string &
$b|_{M^3}=d\beta$; a magnetic membrane may end on a defect line &
$\displaystyle
\frac{2}{2\pi}\int_{M^3}D\wedge(b-d\beta)$ \\
\hline
\end{tabular}
\caption{Elementary non-transparent condensation defects. The bulk
$\mathbb{Z}_2$ toric-code action
$\frac{2}{2\pi}\int_{M^4}b\wedge da$ is implicit.}
\label{tab:elementary-condensation-defects}
\end{table}

We begin with the codimension-1 condensation defects $S_e$ and $S_m$, on which electric and magnetic excitations $e_\text{3D}$ and $m_\text{3D}$ of a bulk toric code are condensed, respectively. The field theory representations of $S_e$ and $S_m$ in the 2+1d toric code were identified in \cite{Roumpedakis:2022aik}, and have a natural generalization to the 3+1d toric code. Namely, to condense $e_\text{3D}$ particles on a 3-dimensional manifold $\mathcal{M}^3$, we may write
\begin{equation}
    S_e=\frac{2}{2\pi} \int_{\mathcal{M}_L^4} a_L \wedge d b_L+\frac{2}{2\pi} \int_{\mathcal{M}_R^4} a_R \wedge d b_R-\frac{2}{2\pi} \int_{\mathcal{M}^3} \Phi d\left(b_L-b_R\right).
\label{eq:Se}
\end{equation}
In the above, the 4-dimensional manifolds $\mathcal{M}_{L,R}^4$ exist to the left and right of the 3-dimensional defect at $\mathcal{M}^3$ respectively, with $\partial\mathcal{M}_L^4=\overline{\partial\mathcal{M}_R^4}=\mathcal{M}^3$. Following the conventions described above, the 1-form gauge field $a_{L,R}$ couples to $e_\text{3D}^{(L,R)}$ particles while the 2-form gauge fields $b_{L,R}$ couple to $m_\text{3D}^{(L,R)}$ strings on $\mathcal{M}_L^4$ and $\mathcal{M}_R^4$, respectively. Furthermore, the compact scalar field $\Phi\sim\Phi+2\pi$ lives on $\mathcal{M}^3$. The equations of motion (EOM) fix the gauge fields to be flat in the bulk. Following Stokes' theorem, the EOM on the defects are given by:
\begin{equation}
    \left.a_L\right|_{\mathcal{M}^3}=\left.a_R\right|_{\mathcal{M}^3}=d \Phi,\qquad \left.d(b_R - b_L)\right|_{\mathcal{M}^3} = 0.
\end{equation}
Alternatively we can write
\begin{align}
    S_e=\frac{2}{2\pi}\int_{\mathcal{M}^4} b\wedge da + \frac{2}{2\pi}\int_{\mathcal{M}^3}C\wedge(a - d\Phi),
\label{eq:Se-higher-gauging}
\end{align}
where $a$ couples to $e_\text{3D}$ particles and $b$ couples to $m_\text{3D}$ strings in the bulk, which explicitly 1-gauges the 2-form symmetry generated by the Wilson line $\exp(i\int_\gamma a)$ on $\mathcal{M}^3$. The EOM on the defects are given by:
\begin{equation}
    \left.a\right|_{\mathcal{M}^3}=d \Phi,\qquad \Delta b = C,\qquad dC = 0,
    \label{eq:eom-se}
\end{equation}
where $\Delta b$ is the discontinuity of field $b$ on $\mathcal{M}^3$, such that $\Delta b\equiv \lim_{x\rightarrow 0^+} b-\lim_{x\rightarrow 0^-} b$ if $\mathcal{M}^3$ lies on the $x=0$ hyperplane. The first equation above is consistent with the condensation of $e_{\text{3D}}$ on the defect, since we can define the gauge-invariant bulk Wilson line on a path $\gamma$ ending at points $p,q\in \mathcal{M}^3$ as
\begin{equation}
    W_e(\gamma) = \exp\left[i\int_\gamma a + i \Phi(p) - i \Phi(q)\right].
\end{equation}
Also consistent with condensation of $e_\text{3D}$ on $\mathcal{M}^3$ is the fact that, following the EOM in Eq.~\eqref{eq:eom-se}, this operator evaluates to 1 when $\gamma$ is defined strictly on the defect: $W_e(\gamma)=1$ for $\gamma\subset\mathcal{M}^3$. Finally, with the insertion of this Wilson line operator, the EOM is modified:
\begin{equation}
    d\Delta b = dC=\pi(\delta_q^{(3)}-\delta_p^{(3)}).
\end{equation}
The surface operator for $b$ surrounding the point $q$ thus measures the condensed charge. On the other hand, a closed Wilson line $W_e(\gamma)$ generally measures the flux through $\mathcal{S}$ for $\partial\mathcal{S}=\gamma$. Since $W_e(\gamma)=1$ for all $\gamma \subset \mathcal{M}^3$, fluxes are confined on the defect, which is consistent with the condensation of charge (see Appendix \ref{app:duality-chains} for clarification on this point). As described in Appendix \ref{app:lattice}, these observations are consistent with the behaviour of the electric Wilson line in the toric code lattice model. 

A similar story holds for $S_m$. Following \cite{Roumpedakis:2022aik}, to condense $m_\text{3D}$ strings on $\mathcal{M}^3$, we may write
\begin{equation} \label{eq: S_m}
    S_m=\frac{2}{2\pi} \int_{\mathcal{M}_L^4} b_L \wedge d a_L+\frac{2}{2\pi} \int_{\mathcal{M}_R^4} b_R \wedge d a_R-\frac{2}{2\pi} \int_{\mathcal{M}^3} \beta \wedge d\left(a_L-a_R\right),
\end{equation}
where $\beta$ is a 1-form gauge field. Following Stokes' theorem, the EOM on the defects are:
\begin{equation}
    \left.b_L\right|_{\mathcal{M}^3}=\left.b_R\right|_{\mathcal{M}^3}=d\beta,\qquad \left.d(a_R-a_L)\right|_{\mathcal{M}^3}=0.
\end{equation}
Alternatively, we can write the theory with an $S_m$ defect as:
\begin{align}
    S_m=\frac{2}{2\pi}\int_{\mathcal{M}^4} b\wedge da + \frac{2}{2\pi}\int_{\mathcal{M}^3}D\wedge(b - d\beta),
\end{align}
which explicitly 1-gauges the 1-form symmetry generated by the 't Hooft surface $\exp(i\int _\Sigma b)$ on $\mathcal{M}^3$. The EOM on the defect are then given by:
\begin{equation}
    b|_{\mathcal{M}^3}=d\beta,\quad \Delta a=-D,\quad dD=0,
    \label{eq:eom-sm}
\end{equation}
where $\Delta a\equiv \lim_{x\rightarrow 0^+} a-\lim_{x\rightarrow 0^-} a$ if $\mathcal{M}^3$ lies on the $x=0$ hyperplane. The first equation enables the $m_\text{3D}$ string to condense on the defect, since we can define the gauge-invariant 't Hooft membrane on a surface $\Sigma$ ending on a line $\ell\subset \mathcal{M}^3$ as
\begin{equation}
    W_m(\Sigma) = \exp\left[i\int_{\Sigma} b - i \int_{\ell}\beta\right].
\end{equation}
Also consistent with the condensation of $m_\text{3D}$ on $\mathcal{M}^3$ is the fact that, following the EOM in Eq.~\eqref{eq:eom-sm}, this operator evaluates to 1 when $\Sigma$ is strictly defined on the defect: $W_m(\Sigma)=1$ for $\Sigma\subset \mathcal{M}^3$. Finally, with the insertion of this membrane operator, the EOM is modified to
\begin{equation}
    d \Delta a=-d D=\pi \delta_{\ell}^{(2)}
\end{equation}
The line operator for $a$ enclosing the endpoint of the $m$-string thus measures the condensed magnetic charge. On the other hand, a closed 't Hooft membrane $W_m(\Sigma)$ generally measures the electric charge contained in $\Sigma$. Since $W_m(\Sigma)=1$ for all $\Sigma\subset\mathcal{M}^3$, charges are confined on the defect, which is consistent with the condensation of flux. Again, see Appendix \ref{app:duality-chains} for clarification on this final point, and see Appendix \ref{app:lattice} for a verification that these observations are consistent with the behaviour of the magnetic 't Hooft membrane in the toric code lattice model. 

\subsection{Transparent gauged SET defects} \label{sec:transparent-gauged-SET-defects}

\begin{table}[t]
\centering
\small
\setlength{\tabcolsep}{3pt}
\renewcommand{\arraystretch}{1.3}
\begin{tabular}{|l|p{0.15\textwidth}p{0.07\textwidth}|p{0.15\textwidth}p{0.12\textwidth}|l|}
\hline
\textbf{Name} &
\makecell[tl]{\textbf{TO before} \\ \textbf{gauging}} &
\textbf{F.C.} &
\makecell[tl]{\textbf{TO after} \\ \textbf{gauging}} &
\textbf{Condensed charge} &
\textbf{Defect action} \\
\hline
$\mathbf{1}$ &
Trivial &
None &
$\mathbb{Z}_2$ toric code &
$e_2$ &
$0$ \\

$S_{\mathrm{LG}}$ &
Trivial &
None
 &
Double semion &
$s\bar{s}$ &
$\displaystyle
\frac{1}{2\pi}\int_{\mathcal{M}^3}a da$ \\

$S_{(\mathbb{Z}_4,\mathbb{Z}_2)}$ &
$\mathbb{Z}_2$ toric code &
$m$ &
$\mathbb{Z}_4$ toric code &
$e_4^2$ &
$\displaystyle
\frac{2}{2\pi}\int_{\mathcal{M}^3}
\left(B+\frac{a}{2}\right) dA$ \\

$S_{e^2m^2}$ &
Double semion &
$s\bar s$  &
$\mathbb{Z}_4$ toric code &
$e_4^2m_4^2$ &
$\displaystyle
\frac{2}{2\pi}\int_{\mathcal{M}^3}
\left(B+\frac{A+a}{2}\right) dA$ \\

$S_{U(1)_8}$ & $U(1)_2$ &
$s$ &
$U(1)_8$ &
$\mathfrak{a}^4$ &$\displaystyle
\frac{2}{4\pi}\int_{\mathcal{M}^3}
\left(A+a\right) dA$
 \\
\hline
\end{tabular}
\caption{Examples of defects transparent to $e_\text{3D}$ obtained from gauged Abelian
$\mathbb{Z}_2$ SETs (F.C. stands for fractionalization class and wedge products are suppressed). In each case, the order-two boson $c$ is condensed
with the bulk electric charge $e_{\mathrm{3D}}$.  The bulk action
$\frac{2}{2\pi}\int_{\mathcal{M}^4}b\wedge da$ is implicit. For $S_{e^2m^2}$, the identification is $s=[e_4m_4]$ and $\bar{s}=[e_4\bar{m}_4]$.}
\label{tab:transparent-defects}
\end{table}

Now, we discuss transparent defects, which may be constructed from condensing order-2 bosons of gauged SETs with bulk $e_{\text{3D}}$ particles. A classification of 2+1d Abelian SETs using $K$-matrix Chern-Simons theories was provided in \cite{Lu:2013jqa}. Generally, a 2+1d Abelian topological order may be described by 
\begin{equation}
    S=\int_{\mathcal{M}^3}\frac{K_{IJ}}{4\pi}a^I\wedge da^J,
\label{eq:CS-action}
\end{equation}
where $K_{IJ}$ is a symmetric integer matrix. If $K_{IJ}$ is an $N\times N$ matrix, and the theory possesses a non-trivial boundary $\partial\mathcal{M}^3\neq0$, then the bulk-boundary correspondence described in \cite{Wen:1995qn} implies the existence of $N$ chiral boson fields $\phi_I$ which capture the edge excitations on $\partial\mathcal{M}^3$. 

Now suppose that we enrich the Abelian topological order with some symmetry $G$. As described in \cite{Lu:2013jqa}, under the action of $g\in G$, these chiral boson fields transform as 
\begin{equation}
    \boldsymbol{\phi}\rightarrow \eta^gW^g\boldsymbol{\phi}+\delta\boldsymbol\phi^g,
\end{equation}
where $\eta^g=\pm1$ for unitary and anti-unitary onsite symmetries, respectively, and $W^g$ is a $GL(N,\mathbb{Z})$ matrix which satisfies $\eta^gK=(W^g)^TKW^g$. For our paper, we will strictly consider $\mathbb{Z}_2$ symmetry-enrichment: $G=\mathbb{Z}_2=\{e,g\}$ where $g\cdot g=e$. We will also focus on enrichments for which no anyon permutation occurs: $W^g=\mathbb{1}$. In this case, each anyon simply acquires a $U(1)$ phase under the application of two consecutive $\mathbb{Z}_2$ symmetry operations. This is known as \textit{symmetry fractionalization}, whose data may be summarized via the fractionalization class $[\omega] \in H^2(G,A)$ where $A$ is the Abelian group of anyons being considered. All of the anyons which braid non-trivially with any anyon of $[\omega]$  are fractionalized, in the sense that their corresponding chiral boson field acquires a non-trivial phase upon applying the global symmetry.

Generally, gauging such a global symmetry will result in an Abelian topological order with a symmetry flux $\varphi$, whose charge vector is $\boldsymbol\ell_\varphi=\frac{1}{2\pi}K\delta\boldsymbol\phi^g$, and the order-2 boson $c$ will generally have $\pi$-statistics with this symmetry flux. In all of the examples below, we will condense $c$ with bulk $e_{\text{3D}}$ particles to obtain a transparent non-invertible defect. 

\subsubsection{$S_{(\mathbb{Z}_4,\mathbb{Z}_2)}$} \label{sec:Z4Z2}

Let us first consider a $\mathbb{Z}_2$ symmetry-enriched $\mathbb{Z}_2$ toric code with
\begin{equation}
    \mathbf{K}=\left(\begin{array}{ll}
0 & 2 \\
2 & 0
\end{array}\right) \oplus\left(\begin{array}{ll}
0 & 1 \\
1 & 0
\end{array}\right),\quad \delta\vec\phi^g=\left(\begin{array}{c}
\pi / 2 \\
0 \\
\pi \\
0
\end{array}\right) \simeq\left(\begin{array}{c}
\pi / 2 \\
0 \\
\pi \\
\pi
\end{array}\right)
\end{equation}
This is case $\#3$ of Table II of \cite{Lu:2013jqa}. In this case, the fractionalization class is $m$, such that the $e$ and $f$ anyons of the toric code are fractionalized under the $\mathbb Z_2$ symmetry. Gauging the $\mathbb{Z}_2$ symmetry results in a twisted $\mathbb{Z}_2\times\mathbb{Z}_2$ toric code, whose action is
\begin{equation}
    S_\text{gSET}^{(\text{TC})}=\int_{\mathcal{M}^3}\frac{2}{2\pi} \bar{B}\wedge d\bar{A}+\frac{2}{2\pi} B\wedge dA-\frac{1}{2\pi}A\wedge d\bar{A}
\label{eq:TC-twisted}
\end{equation}
where $B$ and $A$ couple to the electric and magnetic particles of the original toric code, which we label as $e_2$ and $m_2$, $\bar{B}$ couples to the symmetry flux $\varphi$ and $\bar{A}$ couples to the order-2 boson $c$. Now consider placing this theory in a bulk 3+1d $\mathbb{Z}_2$ toric code and condensing $(c,e_\text{3D})$. The action that describes the bulk toric code with this defect is then given by
\begin{align}
    S_{(\mathbb{Z}_4,\mathbb{Z}_2)}&=S_\text{gSET}^{(\text{TC})}+\int_{\mathcal{M}^3}\frac{2}{2\pi}C\wedge\left ( a+\bar{A} + d\phi \right )+\int_{\mathcal{M}^4}\frac{2}{2\pi}b\wedge da \\
    &=\int_{\mathcal{M}^3}-\frac{2}{2\pi} \bar{B}\wedge da+\frac{2}{2\pi} B\wedge dA+\frac{1}{2\pi}A\wedge da+\int_{\mathcal{M}^4}\frac{2}{2\pi}b\wedge da
\end{align}
where $\phi$ is a Lagrange multiplier that sets $C$ to be a flat $\mathbb{Z}_2$ gauge field, and $b$ and $a$ couple to bulk magnetic and electric excitations. Since summing over the flat $\mathbb{Z}_2$ sectors of $C$ enforces trivial holonomy of $a+\bar{A}$, we may write $\bar{A}=$ $-a-d \phi$. Finally, we may absorb the first term into the part of the bulk toric code that lives on $\mathcal{M}^3$ via a field redefinition $b\rightarrow b + \delta_{\mathcal{M}^3}\wedge \bar{B}$. In the following, we formulate this as an explicit $GL(5,\mathbb{Z})$ transformation for later generalizations. With respect to the basis $\{B,A,a,\bar{B},b\}$, the $K$-matrix is
\begin{equation}
    K=\left(\begin{array}{ccccc}
0 & 2 & 0 & 0 & 0 \\
2 & 0 & 1 & 0 & 0 \\
0 & 1 & 0 & -2 & 2 \\
0 & 0 & -2 & 0 & 0 \\
0 & 0 & 2 & 0 & 0
\end{array}\right)
\end{equation}
We can then consider the following $GL(5,\mathbb{Z})$ transformation
\begin{equation}
    W=\left(\begin{array}{lllll}
1 & 0 & 0 & 0 & 0 \\
0 & 1 & 0 & 0 & 0 \\
0 & 0 & 1 & 0 & 0 \\
0 & 0 & 0 & 1 & 1 \\
0 & 0 & 0 & 0 & 1
\end{array}\right)\rightarrow K'=WKW^T=\left(\begin{array}{lllll}
0 & 2 & 0 & 0 & 0 \\
2 & 0 & 1 & 0 & 0 \\
0 & 1 & 0 & 0 & 2 \\
0 & 0 & 0 & 0 & 0 \\
0 & 0 & 2 & 0 & 0
\end{array}\right)
\end{equation}
Importantly, this affects the gauge field vector $\boldsymbol{a}$. At the level of the Chern-Simons term, we have
\begin{equation}
    \boldsymbol{a}^TK\boldsymbol{da}=\boldsymbol{a}^TW^{-1}WKW^T(W^T)^{-1}\boldsymbol{da}=((W^T)^{-1}\boldsymbol{a})^TK'd((W^T)^{-1}\boldsymbol{a}),
\end{equation}
from which we see that $\boldsymbol{a}'=(W^{-1})^T\boldsymbol{a}$. Alternatively, at the level of a Wilson line coupling, we have
\begin{equation}
    \ell_Ia^I=\boldsymbol\ell^T\boldsymbol{a}=(W^{-1}\boldsymbol\ell')^T\boldsymbol{a}=\boldsymbol\ell'^T(W^{-1})^T\boldsymbol{a},
\label{eq:Wilson-line-coupling}
\end{equation}
which yields the same conclusion. In this case, we have
\begin{equation}
    \boldsymbol{a}'=(W^{-1})^T\boldsymbol{a}=\left(\begin{array}{ccccc}
1 & 0 & 0 & 0 & 0 \\
0 & 1 & 0 & 0 & 0 \\
0 & 0 & 1 & 0 & 0 \\
0 & 0 & 0 & 1 & 0 \\
0 & 0 & 0 & -1 & 1
\end{array}\right)\begin{pmatrix}
    B \\ A \\ a \\ \bar{B} \\ b
\end{pmatrix}=\begin{pmatrix}
    B \\ A \\ a \\ \bar{B} \\ b-\bar{B}
\end{pmatrix}:=\begin{pmatrix}
    B \\ A \\ a \\ \bar{B} \\ b'
\end{pmatrix}
\end{equation}
The gauge field $b'=b-\bar{B}$ couples to the symmetry flux $\varphi$ as the endpoint of a bulk $m_{\text{3D}}$ string, which both have $\pi$ statistics with $e_\text{3D}\sim c$.\footnote{Here, the reduction of $b$ to a one-form on the defect is implicit. As a two-form, we have $b'=b-\bar{B}\wedge\delta_{\mathcal{M}_3}$} Before proceeding, note that our twisted $\mathbb{Z}_2\times\mathbb{Z}_2$ toric code in Eq.~\eqref{eq:TC-twisted} is equivalent to a $\mathbb{Z}_4$ toric code. The identification is
\begin{equation}
    e_2\rightarrow e_4, \quad \varphi\rightarrow m_4, \quad c\rightarrow e_4^2, \quad m_2\rightarrow m_4^2.
\end{equation}
We will use the $\mathbb{Z}_4$ toric code labels in the remaining sections. To summarize, we have found that a field theory representation of our condensation defect is
\begin{equation}
    S_{(\mathbb{Z}_4,\mathbb{Z}_2)}=\frac{2}{2\pi}\int_{\mathcal{M}^3} \left ( B+\frac{a}{2} \right )\wedge dA+\int_{\mathcal{M}^4}\frac{2}{2\pi}b'\wedge da
\label{eq:Z4Z2-defect}
\end{equation}
Of course, the same defect can be obtained from condensing $e_\text{3D}$ with $m_4^2$ instead, in which case, the resulting action is that of Eq.~\eqref{eq:Z4Z2-defect} with $B$ replaced by $\bar{B}$ and $A$ replaced by $\bar{A}$.

We comment that such a defect has been discussed in the fracton literature, as layering this defect can create a hybrid fracton order, in particular, the hybrid toric code layers discussed in \cite{HybridFracton}, where there coexist both excitations that are confined to move in two dimensions as well as fully mobile particles. The corresponding field theory of this hybrid fracton order has also been discussed in \cite{Hsin21Foliated}.

\subsubsection{$S_{e^2m^2}$}

We may also consider condensing $e_\text{3D}$ with $e_4^2m_4^2$. Such a defect may be generated by first gauging a $\mathbb{Z}_2$ symmetry-enriched double semion topological order with fractionalization class $s \bar s$, such that the semions $s$ and $\bar{s}$ are fractionalized under the $\mathbb{Z}_2$ symmetry, and then condensing the order-2 boson with $e_\text{3D}$.\footnote{The identification is $s=[e_4m_4]$ and $\bar{s}=[e_4\bar{m}_4]$} In this case, the theory living on the defect is
\begin{align}
    S_{e^2m^2}&=S_\text{gSET}^{(\text{TC})}+\int_{\mathcal{M}^3}\frac{2}{2\pi}C\wedge\left ( a+A+\bar{A} + d\phi \right )+\int_{\mathcal{M}^4}\frac{2}{2\pi}b\wedge da \\ 
    &=\int_{\mathcal{M}^3}{-\frac{2}{2\pi}\bar{B} dA}-\frac{2}{2\pi}\bar{B} da+{\frac{2}{2\pi}B dA}+{\frac{1}{2\pi}A dA}+{\frac{1}{2\pi}A da}+\int_{\mathcal{M}^4}\frac{2}{2\pi}b da
\end{align}
where we have suppressed wedge products in the last line (and will continue to do so for the remainder of the paper). In the basis $\{b,a,B,\bar{B},A\}$, we can absorb the first and second terms using the following $GL(5,\mathbb{Z})$ transformation:
\begin{equation}
W=\left(\begin{array}{lllll}
1 & 0 & 0 & 0 & 0 \\
0 & 1 & 0 & 0 & 0 \\
0 & 0 & 1 & 0 & 0 \\
1 & 0 & 1 & 1 & 0 \\
0 & 0 & 0 & 0 & 1
\end{array}\right)\rightarrow K'=WKW^T=
\left(\begin{array}{lllll}
0 & 2 & 0 & 0 & 0 \\
2 & 0 & 0 & 0 & 1 \\
0 & 0 & 0 & 0 & 2 \\
0 & 0 & 0 & 0 & 0 \\
0 & 1 & 2 & 0 & 2
\end{array}\right)
\end{equation}
The new gauge fields are 
\begin{equation}
    \boldsymbol{a}'=(W^{-1})^T\boldsymbol{a}=\left(\begin{array}{ccccc}
1 & 0 & 0 & -1 & 0 \\
0 & 1 & 0 & 0 & 0 \\
0 & 0 & 1 & -1 & 0 \\
0 & 0 & 0 & 1 & 0 \\
0 & 0 & 0 & 0 & 1
\end{array}\right)\begin{pmatrix}
    b \\ a \\ B \\ \bar{B} \\ A
\end{pmatrix}=\begin{pmatrix}
    b-\bar{B} \\ a \\ B-\bar{B} \\ \bar{B} \\ A
\end{pmatrix}:=\begin{pmatrix}
    b' \\ a \\ B' \\ \bar{B} \\ A
\end{pmatrix}
\end{equation}
Hence, the result is 
\begin{equation}
    S_{e^2m^2}=\int_{\mathcal{M}^3}\frac{2}{2\pi}\left ( B'+\frac{a}{2} \right )dA+\frac{1}{2\pi}AdA+\int_{\mathcal{M}^4}\frac{2}{2\pi}b'da
\label{eq:e2m2-defect}
\end{equation}
Similar to above, $b'$ couples to the symmetry flux $\varphi$ as the endpoint of a bulk $m_{\text{3D}}$ string, which both have $\pi$-statistics with $e_\text{3D}\sim e_4^2m_4^2$.

\subsubsection{$S_{U(1)_8}$}

As an example of a defect that is chiral, we consider the chiral semion $U(1)_2$ theory enriched by a $\mathbb Z_2$ symmetry that fractionalizes the semion. Specifically, we consider
\begin{equation}
    K=2\oplus\begin{pmatrix}
        0 & 1 \\ 1 & 0
    \end{pmatrix},\quad \delta\vec\phi^g=\begin{pmatrix}
        \pi/2 \\ \pi \\ 0
    \end{pmatrix}
\end{equation}
This is case $\#3$ of Table IV of \cite{Lu:2013jqa}. Gauging the $\mathbb{Z}_2$ symmetry results in an action of the form
\begin{equation}
    S_\text{gSET}^{(\text{LS})}=\int_{\mathcal{M}^3}\frac{2}{4\pi}A\wedge dA-\frac{1}{2\pi}B\wedge dA+\frac{2}{2\pi}B\wedge dC
\label{eq:LS}
\end{equation}
where $A$ couples to a semion $s$, $B$ couples to the order-2 boson $c$, and $C$ couples to the symmetry flux $\varphi$. Again, let us consider placing this theory in a bulk 3+1d $\mathbb{Z}_2$ toric code and condensing $(c,e_\text{3D})$. The action that describes the bulk toric code with this defect is given by
\begin{align}
    S_{U(1)_8}&=S_\text{gSET}^{(\text{LS})}+\int_{\mathcal{M}^3}\frac{2}{2\pi}H\wedge (a+B+d\phi)+\int_{\mathcal{M}^4}\frac{2}{2\pi}b\wedge da \\
    &={\int_{\mathcal{M}^3}\frac{2}{4\pi}A\wedge dA}+{{\frac{1}{2\pi}a\wedge dA}}-\frac{2}{2\pi}a\wedge dC+\int_{\mathcal{M}^4}\frac{2}{2\pi}b\wedge da
\end{align}
where we have used the fact that integrating $H$ out sets $2B=-2a-2d\phi$. Similar to the examples above, we may apply a simple $GL(4,\mathbb{Z})$ transformation to absorb the third term. The result is 
\begin{equation}
    S_{U(1)_8}=\int_{\mathcal{M}^3}\frac{2}{4\pi}(A+a)dA+\int_{\mathcal{M}^4}\frac{2}{2\pi}b'da
\label{eq:U(1)8-defect}
\end{equation}
where $b'=b-C\wedge \delta_{\mathcal{M}^3}$ once again couples to the symmetry flux $\varphi$ as the endpoint of a bulk $m$-string, which both have $\pi$ statistics with $e_\text{3D}\sim c$. Before proceeding, note that our theory in Eq.~\eqref{eq:LS} is equivalent to a $U(1)_8$ theory. The identification is
\begin{equation}
    \varphi\rightarrow \mathfrak{a},\quad s\rightarrow \mathfrak{a}^2,\quad c\rightarrow \mathfrak{a}^4.
\label{eq:U(1)8-labels}
\end{equation}
We will use the $U(1)_8$ labels in the remaining sections.

\subsection{Defects not transparent to $e_\text{3D}$}

Here, we discuss non-transparent condensation defects constructed from gauged SETs. Generally, to construct such a defect on a 3-dimensional spacetime manifold $\mathcal{M}^3$, one requires distinct bulk toric codes to the left and right of $\mathcal{M}^3$, whose actions we will generally express as $\frac{2}{2\pi}\int_{\mathcal{M}_L^4}b_Lda_L$ and $\frac{2}{2\pi}\int_{\mathcal{M}_R^4}b_Rda_R$, where $\partial\mathcal{M}_L^4=\overline{\partial\mathcal{M}_R^4}$, respectively. Then, if $a_{L,R}$ couples to electric excitations $e_\text{3D}^{(L,R)}$, a non-transparent non-invertible defect may be constructed by condensing $e_\text{3D}^{(L)}$ with an order-2 boson $c$ of the chosen gauged SET on $\mathcal{M}^3$, and furthermore condensing $e_\text{3D}^{(R)}$ with a distinct order-2 boson $c'\neq c$, such that $c$ and $c'$ have trivial mutual braiding. Below, we discuss a concrete example for the gauged $\mathbb{Z}_2$ symmetry-enriched $\mathbb{Z}_2$ toric code, for which the order-2 bosons include $e_4^2$ and $m_4^2$.

\subsubsection{Type-II SPT defect} \label{sec:type-ii-defect}

Let us consider such an example of a non-invertible defect not transparent to $e_\text{3D}$. This defect can be obtained from starting with two copies of the 3+1d toric code and considering a gapped boundary corresponding to the type-II cocycle $\frac{1}{2\pi} a_1\wedge da_2$. Unfolding the two toric codes gives a gapped interface between the toric code and itself. For this reason, we call the corresponding defect the type-II SPT defect. This defect has also been studied in \cite{li2024domain} where it was found that when pushing a bulk $e_{\text{3D}}$ particle to the other side, it becomes an $m_{\text{3D}}$ semi-loop anchored with domain wall point excitations. Therefore it is not a domain wall transparent to the bulk $e_{\text{3D}}$ particles. 

To facilitate the construction, we instead consider constructing the defect via condensation. We start with the gauged type-II SPT, namely the $\mathbb{Z}_4$ toric code, and consider condensing left bulk $e_{\text{3D}}$ particles with $m_4^2$ and right bulk $e$-particles with $e_4^2$. In this case, it is clear that the bulk $e_{\text{3D}}$ particle cannot move from the left to the right.

The action that describes the theory living on the defect is
\begin{align}
    S_\text{II}&=S_\text{gSET}^{(\text{TC})}+\frac{2}{2 \pi}\int_{\mathcal{M}^3}C_L \left(a_L-A + d\phi_L\right)+ C_{R} \left(a_R-\bar{A}+ d\phi_R\right)+\int_{\mathcal{M}_L^4}\frac{2}{2\pi}b_L da_L+\int_{\mathcal{M}_R^4}\frac{2}{2\pi}b_R da_R \nonumber\\
    &=\int_{\mathcal{M}^3} \frac{2}{2 \pi} B  d a_L+\frac{2}{2 \pi} \bar{B}  d a_R-\frac{1}{2 \pi} a_R  d a_L+\int_{\mathcal{M}_L^4}\frac{2}{2\pi}b_L da_L+\int_{\mathcal{M}_R^4}\frac{2}{2\pi}b_R da_R,
\end{align}
where $b_{L,R}$ couple to $m_{\text{3D}}$ strings and $a_{L,R}$ couples to $e_{\text{3D}}$ particles in the left and right bulk, respectively. We can then apply a straightforward $GL(6,\mathbb{Z})$ transformation to absorb the first and second terms. The resulting action is 
\begin{equation}
    S_\text{II}=\int_{\mathcal{M}^3} -\frac{1}{2 \pi} a_R  d a_L+\int_{\mathcal{M}_L^4}\frac{2}{2\pi}b_L' da_L+\int_{\mathcal{M}_R^4}\frac{2}{2\pi}b_R' da_R,
\end{equation}
where $b_L'=b_L+B\wedge\delta_{\mathcal{M}_3}$ and $b_R'=b_R+\bar{B}\wedge\delta_{\mathcal{M}_3}$. $b_L'$ couples to $e_4$ as the endpoint of a left $m_{\text{3D}}$ string, which has $\pi$-statistics with $e_\text{3D}^{(L)}\sim m_4^2$. Similarly, $b_R'$ couples to $m_4$ as the endpoint of a right $m_{\text{3D}}$ string, which has $\pi$-statistics with $e_\text{3D}^{(R)}\sim e_4^2$. We have thus recreated the anchoring picture of this domain wall. Furthermore, the above action shows exactly that this domain wall can be obtained from a type-II SPT-sewing~\cite{li2024domain}.

\subsection{Comments on twisting} \label{sec:twisting}

In this section, we define the twisted form of the $K$-matrices of gauged SETs, and illustrate why such forms are generally convenient for deriving the field theory representations of the corresponding condensation defects. We do so by clarifying the subtleties that arise when untwisted forms of the $K$-matrices are used instead.

\subsubsection{Field theory representations from untwisted $K$-matrices}

In the above discussion, we resorted to using the twisted $K$-matrices, in which the order-2 boson is identified with a charge vector of the form $\boldsymbol{\ell}_c=(0,...,0,1,0)^T$. Such a representation is generally convenient for deriving the field theory representations of condensation defects. As an example, consider deriving the field theory of the $(\mathbb{Z}_4,\mathbb{Z}_2)$ defect using the untwisted $K$-matrix for the $\mathbb{Z}_4$ toric code. In this case, we may write
\begin{equation}
    S_{(\mathbb{Z}_4,\mathbb{Z}_2)}=\int_{\mathcal{M}^3}\frac{4}{2\pi}BdA+\frac{2}{2\pi}C(a+2A+d\phi)+\int_{\mathcal{M}^4}\frac{2}{2\pi}bda,
\end{equation}
where $B$ couples to $m_4$ and $A$ couples to $e_4$. The action is invariant under the 1-form gauge symmetry given by $B\rightarrow B+\Lambda$, $b\rightarrow b+\Lambda\wedge \delta_{\mathcal{M}^3}$ and $C\rightarrow C-d\Lambda$. Naively integrating out $C$ as $a=-2A$ does not produce the same result as that of Section \ref{sec:Z4Z2}. This is not surprising, since solutions of $a+A=0$ are of the form $a=-A\bmod2\pi$ while solutions of $2a+4A=0$ are of the form $a=-2A\bmod\pi$. Instead, since $C$ is a $\mathbb{Z}_2$ gauge field, we can take $C=dA'/2$ for some new gauge field $A'$. Then, we have
\begin{align}
    S_{(\mathbb{Z}_4,\mathbb{Z}_2)}&=\int_{\mathcal{M}^3}\frac{2}{2\pi}\left (2B+A' \right ) dA+\frac{1}{2\pi}A' da+\int_{\mathcal{M}^4}\frac{2}{2\pi}b da \\
    &=\int_{\mathcal{M}^3}\frac{2}{2\pi}\left ( A+\frac{a}{2} \right )d\tilde{A}+\int_{\mathcal{M}^4}\frac{2}{2\pi}b'da,
\end{align}
where we have used a $GL(5,\mathbb{Z})$ transformation in the second line that identifies $\tilde{A}=2B+A'$ and $b'=b-B\wedge \delta_{\mathcal{M}^3}$. Since $\tilde{A}$ couples to $m_4^2$, the result is consistent with Eq.~\eqref{eq:Z4Z2-defect}.

As another example, for the $S_{e^2m^2}$ defect, we may be tempted to write
\begin{equation}
    S_{e^2m^2}^\text{naive}=\int_{\mathcal{M}^3}\frac{4}{2\pi}BdA+\frac{2}{2\pi}C(a+2A+2B+d\phi)+\int_{\mathcal{M}^4}\frac{2}{2\pi}bda
\end{equation}
However, such an action is clearly not invariant under the 1-form gauge symmetry, which is now given by,
\begin{equation}
    B \mapsto B+\Lambda, \quad A \mapsto A+\Lambda, \quad C \mapsto C-d \Lambda, \quad b \mapsto b+\Lambda \wedge \delta_{\mathcal{M}^3} .
\end{equation}
and requires an additional term of the form $\frac{2}{4\pi}A'dA'$ where we have again taken $C=dA'/2$. The appropriate action is therefore given by
\begin{align}
    S_{e^2m^2}&=\int_{\mathcal{M}^3}\frac{4}{2\pi}BdA+{\frac{2}{2\pi}AdA'}+{\frac{2}{2\pi}BdA'}+{\frac{2}{4\pi}A'dA'}+{\frac{1}{2\pi}adA'}+\int_{\mathcal{M}^4}\frac{2}{2\pi}bda \\
    &=\int_{\mathcal{M}^3} \frac{2}{2 \pi}\left(\tilde{B}+\frac{{a}}{2}\right) d \tilde{A}+\frac{1}{2 \pi} \tilde{A} d \tilde{A}+\int_{\mathcal{M}^4}\frac{2}{2 \pi} b' d{a},
\end{align}
where we have used a $GL(5,\mathbb{Z})$ transformation in the second line that identifies $\tilde{A}=2B+A'$, $\tilde{B}=A-B$ and $b'=b-B\wedge \delta_{\mathcal{M}^3}$. Since $\tilde{B}$ couples with $e_4\bar{m}_4$ and $\tilde{A}$ couples with $m_4^2$, the result is consistent with Eq.~\eqref{eq:e2m2-defect}. Similarly, for the case of the $U(1)_8$ defect, for which the untwisted $K$-matrix is $K\simeq 8$, we may write
\begin{equation}
    S_{U(1)_8}^\text{naive}=\int_{\mathcal{M}^3}\frac{8}{4\pi}A dA+\frac{2}{2\pi}H (a+4A+d\phi)+\int_{\mathcal{M}^4}\frac{2}{2\pi}b da,
\end{equation}
where $A$ couples to $\mathfrak{a}$ (see Eq.~\eqref{eq:U(1)8-labels}). Again, the naive minimal coupling for $H$ is in fact not invariant under the 1-form gauge symmetry given by $A\rightarrow A+\Lambda$, $b\rightarrow b+\Lambda\wedge \delta_{\mathcal{M}^3}$ and $H\rightarrow H-d\Lambda$,
and requires an additional term of the form $\frac{2}{4\pi}A'dA'$. Taking $H=dA'/2$ then yields
\begin{align}
    S_{U(1)_8}&=\int_{\mathcal{M}^3}\frac{8}{4\pi}A dA+{\frac{1}{2\pi}adA'}+\frac{4}{2\pi}AdA'+{\frac{2}{4\pi}A' dA'}+\int_{\mathcal{M}^4}\frac{2}{2\pi}b da \\
    &=\int_{\mathcal{M}^3} \frac{1}{2 \pi}(\tilde{A}+{a}) d \tilde{A}+\int_{\mathcal{M}^4}\frac{2}{2 \pi} b'  d{a},
\end{align}
where we have used a $GL(4,\mathbb{Z})$ transformation in the second line that identifies $\tilde{A}=2A+A'$ and $b'=b-A\wedge \delta_{\mathcal{M}^3}$. Since $\tilde{A}$ couples to $s=\mathfrak{a}^2$, the result is consistent with Eq.~\eqref{eq:U(1)8-defect}.

\subsubsection{Twisting the $K$-matrices}

These examples are hopefully sufficient to convince one that deriving the field theory representations of condensation defects is generally easier using the twisted $K$-matrices. To derive the twisted $K$-matrix from the untwisted $K$-matrix, we simply need to identify a $GL(\dim K,\mathbb{Z})$ transformation that maps the charge vector for the order-2 boson to a unit vector. Doing so requires a primitive charge vector, meaning that its components have greatest common divisor one. If necessary, we adjoin a trivial block \(H=\begin{pmatrix}
    0 & 1 \\ 1 & 0
\end{pmatrix}\) and attach one of its local bosons to obtain a primitive representative of the order-2 boson. For example, for the gauged $\mathbb{Z}_2$ symmetry-enriched $\mathbb{Z}_2$ toric code, we may identify $W$ such that
\begin{equation}
    (W^{-1})^T\begin{pmatrix}
        A \\ B \\ \eta \\ \tilde\eta
    \end{pmatrix}=\begin{pmatrix}
        A \\ B \\ 2A+p\eta+q\tilde\eta \\ 2B+r\eta+s\tilde\eta
    \end{pmatrix},
\end{equation}
where $\eta,\tilde\eta$ are transparent bosons. Since we require $\det W=\pm1$ for the transformation to be $GL(\dim K,\mathbb{Z})$, we require that $ps-qr=\pm1$. Taking $p=1$, $s=-1$ and $q=r=0$ yields Eq.~\eqref{eq:TC-twisted}. Similarly, for the gauged $\mathbb{Z}_2$ symmetry-enriched bosonic Laughlin state at $\nu=1/2$, we may identify $W$ such that 
\begin{equation}
(W^{-1})^T\begin{pmatrix}A \\ \eta \\ \tilde\eta\end{pmatrix}=\begin{pmatrix} A \\ 2A+p\eta+q\tilde\eta \\ 4A+r\eta+s\tilde\eta \end{pmatrix}\Rightarrow (W^{-1})^T=\begin{pmatrix} 1 & 0 & 0 \\ 2 & p & q \\ 4 & r & s\end{pmatrix}
\end{equation}
for which $\det W=\pm1$ once again requires $ps-qr=\pm1$. Taking $p=r=1$, $q=0$ and $s=-1$ then yields Eq.~\eqref{eq:LS}.

\section{Fusion} \label{sec:fusion}

To summarize the previous section, we began by reviewing the field theory representations of $S_e$ and $S_m$, on which electric point excitations $e_\text{3D}$ and magnetic string excitations $m_\text{3D}$ of a 3+1d toric code are condensed, respectively. We then identified and derived the field theories of transparent and non-transparent non-invertible condensation defects from gauged SETs, including $S_{(\mathbb{Z}_4,\mathbb{Z}_2)}$ and $S_\text{II}$ from the gauged $\mathbb{Z}_2$ symmetry-enriched toric code, $S_{e^2m^2}$ from the gauged $\mathbb{Z}_2$ symmetry-enriched double semion topological order, and $S_{U(1)_8}$ from the gauged $\mathbb{Z}_2$ symmetry-enriched chiral semion topological order (bosonic Laughlin state at filling fraction $\nu=1/2$).

Having done so, we now compute their fusion rules. In Section \ref{sec:algorithm}, we present an algorithm for computing the decoupled partition functions that result from fusing transparent defects from gauged SETs, followed by several concrete examples. In the examples considered, we find
\begin{align}
    S_{(\mathbb{Z}_4,\mathbb{Z}_2)}\times S_{(\mathbb{Z}_4,\mathbb{Z}_2)}=\mathcal{Z}_\text{TC}S_{(\mathbb{Z}_4,\mathbb{Z}_2)} \quad \text{ and } \quad S_{e^2m^2}\times S_{e^2m^2}=\mathcal{Z}_\text{TC}S_{e^2m^2},
\end{align}
where $\mathcal{Z}_\text{TC}$ is the partition function of a decoupled 2+1d $\mathbb{Z}_2$ toric code, while 
\begin{equation}
    S_{(\mathbb{Z}_4,\mathbb{Z}_2)} \times S_{e^2m^2}=\mathcal{Z}_\text{DS}S_{(\mathbb{Z}_4,\mathbb{Z}_2)}=\mathcal{Z}_\text{DS}S_{e^2m^2},
\end{equation}
where $\mathcal{Z}_\text{DS}$ is the partition function of a decoupled double semion theory. Regarding the $U(1)_8$ defect, we find
\begin{equation}
S_{U(1)_8}^{\times3}=\mathcal{Z}_\text{3F}S_\text{LG}S_{\overline{U(1)_8}},
\end{equation}
where $\mathcal{Z}_\text{3F}$ is a decoupled three-fermion theory. Then, in Section \ref{sec:fusion-non-transparent}, we present the appropriate modification of this algorithm to non-transparent defects from gauged SETs, and discuss the self-fusion of $S_\text{II}$ as an example. There, we find that three copies of type-II SPT defects are required to yield a decoupled partition function, and that the corresponding fusion rule is
\begin{equation}
    S_\text{II}^{\times 3}=\mathcal{Z}_4S_\text{II},
\end{equation}
where $\mathcal{Z}_4$ is the partition function of a $\mathbb{Z}_4$ gauge theory. In Section \ref{sec:Se-fusion}, we review the self-fusion of $S_e$, derive a general formula for the fusion of $S_e$ with transparent defects from gauged SETs, and compute the fusion of $S_e$ with $S_\text{II}$. In particular, we find that
\begin{equation}
    S_\text{gSET}^\text{cond}\times S_e=\mathcal{Z}_0 S_e,
\end{equation}
where $\mathcal{Z}_0$ is the decoupled partition function of the SET used to construct the gauged SET defect $S_\text{gSET}^\text{cond}$ before global symmetry-enrichment, while
\begin{equation}
    S_e\times S_\text{II}=S_{em}\quad \text{ and } \quad S_\text{II}\times S_e=S_{me}.
\end{equation}
Finally, in Section \ref{sec:Sm-fusion}, we review the self-fusion of $S_m$, derive a general formula for the fusion of $S_m$ with transparent defects from gauged SETs, and compute the fusion of $S_m$ with $S_\text{II}$. We verify that
\begin{equation}
    S_m\times S_\text{gSET}^\text{cond}\times S_m=\mathcal{Z}_\text{gSET}S_m,
\end{equation}
where $\mathcal{Z}_\text{gSET}$ is the partition function of the gauged SET.

\subsection{Algorithm for fusion of transparent gauged SET defects} \label{sec:algorithm}

As described in \cite{Delmastro:2019vnj}, the one-form symmetry group $G$ of $K$ can be determined by computing its Smith normal form. If the Smith normal form of $K$ is $\text{diag}(k_1,...,k_n)$, then the one-form symmetry group is simply
\begin{equation}
G\cong\bigoplus_{i=1}^n \mathbb{Z}_{k_i}
\end{equation}
Following the algorithm presented in Appendix C of \cite{Ma:2020svo}, we may decompose $K$ into a set of irreducible classes, which are labeled by letters $A$ through $F$ in \cite{Wang:2020nmz}. Suppose that we find from the Smith decomposition of $K$ that
\begin{equation}
    G\cong\mathbb{Z}_{p_1^{r_1}}^{m_1}\oplus\cdots\oplus\mathbb{Z}_{p_n^{r_n}}^{m_n}
\end{equation}
A single step in the block decomposition of $K$ involves identifying some anyon $x$ such that $p_i^{r_i}b(x,x)$ is coprime with $p_i$ for some $i$. Here, $b$ is a symmetric bilinear function which gives the braiding statistic $e^{2\pi ib(x,y)}$ between anyons $x$ and $y$. If such an $x$ exists, then we can perform a change of basis with respect to $x$ and a basis for the orthogonal complement of $x$. If such an $x$ does not exist, then we may identify some order $2^{r_i}$ anyon $x$, for which one can show that there always exists $y$ within a nondegenerate homogeneous \(2\)-primary block, such that $2^{r_i-1}b(x,y)=1/2$. In this case, the first step in the block decomposition is to perform a change of basis with respect to $x$, $y$ and a basis for the orthogonal complement of $x$ and $y$.

Ultimately, we will use this block decomposition algorithm to identify decoupled partition functions that arise from the fusion of defects. To be decoupled, the anyons of such a partition function must braid trivially with the $m_{\text{3D}}$ string and exclude $m_\text{3D}$. If the gauge field coupling to the dressed magnetic string is fixed, which we referred to as $b'$ in the above examples, then mathematically, this implies $x$ (or $x$ and $y$) must belong to
\begin{equation}
    \Xi:=\text{ker}(\boldsymbol{\ell}_b^TK^{-1})\cap\text{ker}(\boldsymbol{\ell}_b^T),
\label{eq:Xi}
\end{equation}
where $\boldsymbol{\ell}_b$ is the charge vector of the anyon that couples to $b'$ (recall that $b'$ couples to a bulk magnetic string, which is dressed with a symmetry flux at the endpoint) and the latter condition simply projects out the component of the charge vector along $b'$. Note that $\text{ker}(\boldsymbol{\ell}_b^TK^{-1})$ holds mod 1: trivial braiding with $x$ implies that $\boldsymbol{\ell}_b^TK^{-1}x^T\in\mathbb{Z}$. More generally, we are also free to modify the dressing of the magnetic string itself, as long as the surface anyon with which it is dressed retains $\pi$-statistics with $e_{3D}$. Then, the requirement for the gauge fields of the decoupled theory is that they braid trivially with this new string.

Let us take $X$ to be the matrix whose rows are $x$ or $x$ and $y$. If the inverse of the braiding matrix of $x$ or $x$ and $y$ is a non-integer matrix, then the braiding matrix must be enlarged by adding transparent bosons according to the procedure described in Appendix C of \cite{Ma:2020svo}. In this case, $X$ must include an additional row for each transparent boson, and the full $K$-matrix must be extended as 
\begin{equation}
    K\mapsto K_\text{ext}=K\oplus H,
\end{equation}
where $H$ couples to the additional transparent bosons. We will generally use $K_\text{ext}$ and note that $K_\text{ext}$ reduces to $K$ when no enlargement is necessary. Let us also define $N:=\dim K_\text{ext}$.

Simply performing a change of basis with respect to the anyons corresponding to the rows of $X$ does not guarantee that the corresponding matrix transformation of $K$ is $GL(N,\mathbb{Z})$. To identify a $GL(N,\mathbb{Z})$ transformation $W$ such that the first $d$ rows of $(W^{-1})^T$ are $X$, we may again use the Smith normal form. If $X$ has $d$ rows and the Smith decomposition of $X$ is
\begin{equation}
    UXV=\begin{pmatrix}
        \mathbb{1}_d & 0_{d\times(N-d)}
    \end{pmatrix},
\label{eq:UXV}
\end{equation}
where $U\in GL(d,\mathbb{Z})$ and $V\in GL(N,\mathbb{Z})$ generally, then the following transformation is $GL(N,\mathbb{Z})$:
\begin{equation}
    P=(W^{-1})^T:=\begin{pmatrix}
        U^{-1} & 0 \\ 0 & \mathbb{1}_{N-d}
    \end{pmatrix}V^{-1}=\begin{pmatrix}
        X \\ c_1 \\ \vdots \\ c_{N-d}
    \end{pmatrix}.
\label{eq:P-SNF}
\end{equation}
The fact that $W$ in Eq.~\eqref{eq:P-SNF} is $GL(N,\mathbb{Z})$ follows trivially from the fact that $U\in GL(d,\mathbb{Z})$ and $V\in GL(N,\mathbb{Z})$. In Appendix \ref{app:algorithm}, we show that a $GL(N,\mathbb{Z})$ transformation constructed out of $X$ exists if and only if Eq.~\eqref{eq:UXV} holds. While $W$ is unimodular, it is not necessarily the case that $c_1,...,c_{N-d}$ lie in the orthogonal complement of the rows of $X$, such that the new $K$-matrix block-diagonalizes. However, we may modify these rows as
\begin{equation}
    c_i\rightarrow z_i=c_i-m_i^TX
\end{equation}
for some $m_i\in\mathbb{Z}^d$. This guarantees that $W$ is still unimodular, since row operations of the form $R_i\mapsto R_i+\sum_{j\neq i}c_jR_j$ in a matrix of rows $R_i$ do not affect the determinant of that matrix. Now, let us identify $m_i$ such that $z_i$ do lie in the orthogonal complement of the rows of $X$. Precisely, given $q(x, z):=x K^{-1} z^T$, this is the requirement that
\begin{equation}
    XK^{-1}z_i^T=\begin{pmatrix}
        q(x_1,z_i) \\ \vdots \\ q(x_d,z_i)
    \end{pmatrix}=XK^{-1}c_i^T-XK^{-1}X^T m_i=0
\end{equation}
Hence, if we require that $q(x_i,z_j)=0$ for all $i$ and $j$, then it follows that 
\begin{equation}
    m_i=Q^{-1}XK^{-1}c_i^T
\label{eq:mi}
\end{equation}
where $Q=XK^{-1}X^T$ must be invertible. Let us now summarize the algorithm.
\begin{enumerate}
    \item Identify the decomposition $G\cong\mathbb{Z}_{p_1^{r_1}}^{m_1}\oplus\cdots\oplus\mathbb{Z}_{p_n^{r_n}}^{m_n}$ from the Smith decomposition of $K$.
    \stepcounter{enumi}
    \item[\theenumi a.] Identify an order $p_i^{r_i}$ anyon $x\in\ker(\boldsymbol{\ell}_b^T)$ that generates a nondegenerate cyclic subgroup\footnote{By nondegenerate, we mean that if $a\in\mathcal{T}$ for a subgroup $\mathcal{T}$, then braiding $M(a,b)=1$ for every anyon $b\in\mathcal{T}$ implies that $a=1$.}, such that $p_i^{r_i}b(x,x)$ is coprime with $p_i$ for some $i$. If such an anyon does exist, the Smith decomposition of $X$ satisfies Eq.~\eqref{eq:UXV}, and $m_i\in\mathbb{Z}^d$ for all $i$, then apply the $GL(N,\mathbb{Z})$ transformation 
    \begin{equation}
        P'=(W'^{-1})^T=P(c_i\mapsto z_i)
    \label{eq:Pcizi}
    \end{equation}
    as defined in Eq.~\eqref{eq:P-SNF} and \eqref{eq:mi}, and proceed to Step 3. Otherwise, if Eq.~\eqref{eq:UXV} does not hold, or $m_i$ includes non-integer values for any $i$, then there exists no unimodular orthogonal completion for the selected $X$ and $K_\text{ext}$. If an exhaustive search over integral charge vectors $x$ and enlargements fails to generate an $X$ and $K_\text{ext}$ that satisfy these tests, then proceed to Step 2b. 
    \item[\theenumi b.] Identify a pair of anyons $x,y\in\ker(\boldsymbol{\ell}_b^T)$ that generates a non-degenerate subgroup $\langle x,y \rangle \cong \mathbb{Z}_{2^{r_i}}^2$, such that $2^{r_i-1}b(x,y)=1/2$ for some $i$. If such anyons do exist, the Smith decomposition of $X$ satisfies Eq.~\eqref{eq:UXV}, and $m_i\in\mathbb{Z}^d$, then, once again, apply the $GL(N,\mathbb{Z})$ transformation given in Eq.~\eqref{eq:Pcizi}, and proceed to Step 3. Otherwise, if Eq.~\eqref{eq:UXV} does not hold, or $m_i$ includes non-integer values for any $i$, then there exists no unimodular orthogonal completion for the selected $X$ and $K_\text{ext}$. If an exhaustive search over integral charge vectors $x,y$ and enlargements fails to generate an $X$ and $K_\text{ext}$ that satisfy these tests, then there is no decoupled theory.  A straightforward check for no decoupled theory is provided below.
    \item The transformed $K$-matrix will be of the block-diagonal form
    \begin{equation}
        K'=W'KW'^T=K_\text{dec}\oplus K_\text{res},
    \end{equation}
    where $K_\text{dec}$ is the $K$-matrix of the decoupled theory and $K\mapsto K_\text{ext}$ if enlargement is necessary. Repeat the algorithm on $K_\text{res}$.
\end{enumerate}
Generally, one may begin the search with $x\in \Xi$ and $x,y\in\Xi$ in Steps 2a and 2b, respectively, which we will find to be sufficient in the transparent examples below (recall Eq.~\eqref{eq:Xi}). As we described is necessary above, the more general search allows for modifying the dressing of the magnetic string, such that the anyon for the new field coupling to the string is $z_b=c_b-m_b^TX$ where $m_b=Q^{-1}XK_\text{ext}^{-1}c_b^T$ and $c_b$ is the anyon coupling to $b'$.

Furthermore, to rule out the possibility of a decoupled TQFT from the fusion of these defects, we can perform the following check, in which we only consider anyons that braid trivially with all of the condensates. First, we note that all anyons $x$ such that $x^k=c$ for some positive integer $k$, where we recall that $c$ is the order-2 boson that is condensed with the bulk electric charge, cannot belong to a decoupled TQFT. To see this, we note that if any such anyon did belong to a decoupled TQFT, then the braiding of the dressed magnetic string endpoint on the defect with $x$ would be trivial. However, this cannot be the case, since $x^k=c$ has $\pi$ statistics with the bulk magnetic string. Once we have identified all such anyons, we then check if the remaining possible anyons all have trivial statistics with respect to themselves and each other. If this is the case, there can be no decoupled TQFT. We will illustrate this for the case of the $S_{U(1)_8}$ defect, for which three copies are required to yield a non-trivial decoupled TQFT. The calculation of the decoupled TQFT for the three copy fusion will also allow us to illustrate an example of enlargement.

\subsubsection{$S_{(\mathbb{Z}_4,\mathbb{Z}_2)}$ and $S_{e^2m^2}$}

Let us begin by computing the self-fusion of $S_{(\mathbb{Z}_4,\mathbb{Z}_2)}$. Following Eq.~\eqref{eq:Z4Z2-defect}, the action is
\begin{equation}
    S_{(\mathbb{Z}_4,\mathbb{Z}_2)}\times S_{(\mathbb{Z}_4,\mathbb{Z}_2)}=\int_{\mathcal{M}^3}\frac{2}{2\pi}\left ( B_1+\frac{a}{2} \right ) dA_1+\frac{2}{2\pi}\left ( B_2+\frac{a}{2} \right ) dA_2+\int_{\mathcal{M}^4}\frac{2}{2\pi}b' da,
\end{equation}
where $b'=b-\bar{B}_1-\bar{B}_2$ is reduced to a one-form on the defect. Gauge fields $B_i,\bar{B}_i$ and $A_i$ couple to $e_4$, $m_4$ and $m_4^2$ on defect $i$, respectively. With respect to the basis $\{B_1,B_2,A_1,A_2,a,b'\}$, the corresponding $K$-matrix is
\begin{equation}
    K=\begin{pmatrix}
        0 & 0 & 2 & 0 & 0 & 0 \\
        0 & 0 & 0 & 2 & 0 & 0 \\
        2 & 0 & 0 & 0 & 1 & 0 \\
        0 & 2 & 0 & 0 & 1 & 0 \\
        0 & 0 & 1 & 1 & 0 & 2 \\
        0 & 0 & 0 & 0 & 2 & 0
    \end{pmatrix}
\end{equation}
A basis for $\text{ker}(\boldsymbol{\ell}_b^TK^{-1})$ where $\boldsymbol\ell_b=(0,0,0,0,0,1)^T$ is given by the charge vectors corresponding to the anyons coupling to $B_2-B_1$, $A_1$, $A_2$, $2B_1+a$ and $b'$. With respect to these anyons, the braiding matrix is
\begin{equation}
    q=\begin{pmatrix}
0 & -1 / 2 & 1 / 2 & 0 & 0 \\
-1 / 2 & 0 & 0 & 1 & 0 \\
1 / 2 & 0 & 0 & 0 & 0 \\
0 & 1 & 0 & 0 & 0 \\
0 & 0 & 0 & 0 & 0
\end{pmatrix}
\end{equation}
Since all of the diagonal entries are zero, we turn to case 2b. We may take $x=B_2-B_1$ and $y=A_2$. Computing and applying $W'$ according to the steps above, we find
\begin{equation}
    K'=\begin{pmatrix}
        0 & 2 \\ 2 & 0
    \end{pmatrix}\oplus \begin{pmatrix}
        0 & 2 & 1 & 0 \\
2 & 0 & 0 & 0 \\
1 & 0 & 0 & 2 \\
0 & 0 & 2 & 0 \\
    \end{pmatrix}
\end{equation}
with respect to the gauge fields $B:=B_2-B_1$, $A_2$, $A:=A_1+A_2$, $B_1$, $a$ and $b'$. The first block is a decoupled toric code and the second block is another $(\mathbb{Z}_4,\mathbb{Z}_2)$ defect. At the level of the action, we have
\begin{equation}
    S_{(\mathbb{Z}_4,\mathbb{Z}_2)}\times S_{(\mathbb{Z}_4,\mathbb{Z}_2)}=\int_{\mathcal{M}^3} \frac{2}{2 \pi}\left(B_1+\frac{a}{2}\right) d A+\frac{2}{2 \pi} B d A_2+\int_{\mathcal{M}^4}\frac{2}{2\pi}b' da=\mathcal{Z}_{\mathrm{TC}} S_{(\mathbb{Z}_4,\mathbb{Z}_2)}
\end{equation}
Thus, we conclude that by fusing two $(\mathbb{Z}_4,\mathbb{Z}_2)$ defects, one can decouple out a toric code. We remark that this result is known in the fracton literature~\cite{HybridFracton,Hsin21Foliated}, since the hybrid toric code layer is a foliated fracton theory in the sense that the theory allows the exfoliation of lower dimensional topological orders~\cite{ShirleyFoliated18,SlagleFoliated21}.

Similarly, one finds $S_{e^2m^2}\times S_{e^2m^2}=\mathcal{Z}_\text{TC}S_{e^2m^2}$. We can also consider fusing a $(\mathbb{Z}_4,\mathbb{Z}_2)$ defect with an $e^2m^2$ defect. One finds that 
\begin{equation}
    S_{(\mathbb{Z}_4,\mathbb{Z}_2)} \times S_{e^2m^2}=\mathcal{Z}_\text{DS}S_{(\mathbb{Z}_4,\mathbb{Z}_2)}=\mathcal{Z}_\text{DS}S_{e^2m^2}
\end{equation}
where $\mathcal{Z}_\text{DS}$  is a decoupled double semion theory. This fusion emphasizes an important observation of the non-uniqueness of the factorization. Indeed, we note that
\begin{align}
    \mathcal{Z}_\text{DS} \times \mathcal{Z}_\text{DS} = \mathcal{Z}_\text{DS} \times \mathcal{Z}_\text{TC}
\label{eq:DSDS=DSTC}
\end{align} 
If $s_1,\bar{s}_1$ and $s_2,\bar{s}_2$ are the semions and anti-semions of the two double semion theories on the left-hand side of Eq.~\eqref{eq:DSDS=DSTC}, $s,\bar{s}$ are the semion and anti-semion of the double semion theory on the right-hand side of Eq.~\eqref{eq:DSDS=DSTC}, and $e,m$ are the electric and magnetic excitations of the toric code partition function $\mathcal{Z}_\text{TC}$, then the anyons on the two sides are identified as follows:
\begin{equation}
    s_1 = s,\quad \bar{s}_1 = \bar{s}m,\quad s_2= \bar{s}me,\quad \bar{s}_2= \bar{s}e.
\end{equation}
The $\mathbb{Z}_2$ SET of $\mathcal{Z}_\text{DS} \times \mathcal{Z}_\text{DS}$ with symmetry fractionalization $s_2\bar{s}_2$ gives rise to transparent defect $\mathcal{Z}_\text{DS}S_{e^2m^2}$. On the other hand, the $\mathbb{Z}_2$ SET $\mathcal{Z}_\text{DS} \times \mathcal{Z}_\text{TC}$ with symmetry fractionalization $m$ gives rise to defect $\mathcal{Z}_\text{DS}S_{(\mathbb{Z}_4,\mathbb{Z}_2)}$.

\subsubsection{$S_{U(1)_8}$}

As described above, two copies of $S_{U(1)_8}$ are insufficient to produce a decoupled partition function. To see this, note that for $n_1,n_2,k\in\mathbb{Z}$, we may generally consider an anyon of the form
\begin{equation}
    x=s_1^{n_1}s_2^{n_2}c^k,
\end{equation}
which satisfies $x^2=c^{n_1+n_2}$ following $s_1^2=s_2^2=c$ and $c^2=1$. If $n_1+n_2$ is odd, then $x^2=c$, and hence $x$ cannot be an anyon of a decoupled sector for the reason described above. If $n_1+n_2$ is even, then the possible anyons are $1,c,s_1s_2$ and $s_1\bar{s}_2$, which collectively all have trivial braiding statistics. Hence, there is no non-trivial decoupled TQFT from two copies of $S_{U(1)_8}$.

For three copies, the anyons $s_1\bar{s}_2$ and $s_1\bar{s}_3$ have trivial statistics with the condensates and $\bar{\mathfrak{a}}_1\bar{\mathfrak{a}}_2\bar{\mathfrak{a}}_3$ of the $m$-string (recall that $s_i=\mathfrak{a}_i^2$). Indeed, using the algorithm on the $K$-matrix for
\begin{equation}
S_{U(1)_8}^{\times3}=\int_{\mathcal{M}^3}\sum_{i=1}^3\frac{1}{2\pi}\left ( A_i+a \right ) dA_i+\int_{\mathcal{M}^4}\frac{2}{2\pi}b'da,
\end{equation}
where $b'=b-(C_1+C_2+C_3)\wedge \delta_{\mathcal{M}^3}$ couples to $m_\text{3D}\bar{\mathfrak{a}}_1\bar{\mathfrak{a}}_2\bar{\mathfrak{a}}_3$, yields a decoupled three-fermion theory with a braiding matrix of the form
\begin{equation}
    q_\text{3F}=\begin{pmatrix}
        1 & 1/2 \\
        1/2 & 1
    \end{pmatrix}\mapsto \tilde{q}_\text{3F}=\left(\begin{array}{cccc}
1 & \frac{1}{2} & 0 & 0 \\
\frac{1}{2} & 1 & 1 & 0 \\
0 & 1 & 2 & 1 \\
0 & 0 & 1 & 2
\end{array}\right)
\end{equation}
with respect to $A_2-A_1$ and $A_3-A_1$. As described in the explicit example in \cite{Ma:2020svo}, $q_\text{3F}^{-1}$ is not an integer-matrix, but $q_\text{3F}$ may be \textit{enlarged} to $\tilde{q}_\text{3F}$ by adding transparent bosons, such that $\tilde{q}_\text{3F}^{-1}$ is an integer matrix. To obtain $\tilde{q}_\text{3F}$, we add a trivial block $H=\begin{pmatrix} 0 & 1 \\ 1 & 0 \end{pmatrix}$ with transparent bosons $\eta,\tilde\eta$, such that the new extended $K$-matrix is $K_\text{ext} = K \oplus H$, and then take the rows of $X$ to be the charge vectors corresponding to the anyons
\begin{equation}
    x=A_2-A_1, \quad y=A_3-A_1, \quad u=2 A_3+a+\eta, \quad v=\eta+\tilde{\eta},
\end{equation}
for which we can verify that $q(x, u)=q(x,v)=q(y,v)=0$, $q(y, u)=q(u, v)=1$ and $q(u, u)=2$. Following the algorithm, the $K$-matrix may be block diagonalized as
\begin{equation}
P^{-T}(K \oplus H) P^{-1}=\tilde{q}_\text{3F}^{-1} \oplus K_{\mathrm{res}} \quad \text{ where } \quad
K_\text{res}=\left(\begin{array}{ccc}
-2 & 0 & 1 \\
0 & 0 & 2 \\
1 & 2 & -6
\end{array}\right)
\label{eq:U(1)8-Snew}
\end{equation}
with respect to $\mathcal{A}:=-A_1-A_2-A_3-\eta+\tilde\eta$, $b'':=b'+\mathcal{A}$ and $a$, where $b''$ is reduced to a one-form on the defect. This is a condensation defect for the gauged SET described in case $\#4$ of Table IV of \cite{Lu:2013jqa} with $k=-1$ (up to a change of basis). Indeed, if we write the action for this gauged SET and a bulk toric code as
\begin{equation}
    S_\text{gSET}^{(\#4)}=\int_{M^3}-\frac{2}{4 \pi} \mathcal{A} d \mathcal{A}-\frac{1}{2 \pi} \mathcal{A} d A'-\frac{6}{4 \pi} A' d A'-\frac{2}{2 \pi} B' d A'+\int_{\mathcal{M}^4}\frac{2}{2\pi}bda
\end{equation}
for some semion $\mathcal{A}$, order-2 boson $A'$ and symmetry flux $B'$, and condense the order-2 boson with $e_\text{3D}$ by adding a condensation term of the form $\frac{2}{2\pi}C\wedge(a+A'+d\phi)$, then the resulting action is
\begin{align}
S_{\# 4}^\text{cond}&=\int_{M^3}-\frac{2}{4 \pi} \mathcal{A} d \mathcal{A}+\frac{1}{2 \pi} \mathcal{A} d a-\frac{6}{4 \pi} a d a+\frac{2}{2 \pi} B' d a+\int_{\mathcal{M}^4}\frac{2}{2\pi}bda \\
&=\int_{M^3}-\frac{2}{4 \pi} \mathcal{A} d \mathcal{A}+\frac{1}{2 \pi} \mathcal{A} d a-\frac{6}{4 \pi} a d a+\int_{\mathcal{M}^4}\frac{2}{2\pi}b''da,
\label{eq:Scond4}
\end{align}
where $b''=b+B'\wedge \delta_{\mathcal{M}^3}$, which precisely matches Eq.~\eqref{eq:U(1)8-Snew}. It is clear that $\mathcal{A}$ couples to the anti-semion $s:=\bar{s}_1\bar{s}_2\bar{s}_3$ and hence that $A'$ couples to the order-2 boson $c:=\mathfrak{a}_1^4\mathfrak{a}_2^4\mathfrak{a}_3^4$ and $B'$ couples to $\mathfrak{a}_1^5\mathfrak{a}_2^5\mathfrak{a}_3^5$ (this is precisely what $\mathcal{A}-\sum_iC_i$ couples to). To summarize, we have
\begin{equation}
S_{U(1)_8}^{\times3}=\mathcal{Z}_{\text{3F}}S^\text{cond}_{\#4}=\mathcal{Z}_{\text{3F}}S_\text{LG}S_{\overline{U(1)_8}}
\end{equation}
where $S_\text{LG}$ labels the $ada$ term in Eq.~\eqref{eq:Scond4}.

\subsection{Fusion of non-transparent type-II SPT defect} \label{sec:fusion-non-transparent}

The algorithm for the fusion of non-transparent defects requires a simple modification to that of transparent defects. In analogy with above, if the gauge fields coupling to the magnetic strings of the leftmost and rightmost bulk toric codes are fixed, which we referred to as $b_1'$ and $b_{n+1}'$ in the example of the type-II SPT defect, then for $n$ copies, we only require that the selected anyons belong to 
\begin{equation}
    \Xi':=\text{ker}(\boldsymbol{\ell}_{b_1}^TK^{-1})\cap\text{ker}(\boldsymbol{\ell}_{b_{n+1}}^TK^{-1})\cap\text{ker}(\boldsymbol{\ell}_{b_1}^T)\cap\text{ker}(\boldsymbol{\ell}_{b_{n+1}}^T),
\end{equation}
where $\ell_{b_1}$ and $\ell_{b_{n+1}}$ label the charge vectors for $b_1'$ and $b_{n+1}'$, respectively (one may compare this with $\Xi$ in Eq.~\eqref{eq:Xi}). In other words, we require that the anyons $x$ (or $x$ and $y$) braid trivially with and exclude $b_1'$ and $b_{n+1}'$. More generally, we are also free to modify the dressing of the magnetic strings, as long as the surface anyons with which we dress them retain the $\pi$-statistics with the appropriate bulk electric charge. This will in fact be relevant for the example of the type-II SPT defect introduced in Section \ref{sec:type-ii-defect}, which we now discuss.

The condition for no decoupling above now generalizes as follows: if $\mathcal{E}$ is the subgroup generated by condensed order-2 bosons, and the anyon $x^k \in \mathcal{E} \backslash\{1\}$, then $x$ cannot belong to a decoupled sector. Let us apply this here to show that two copies are insufficient to yield a decoupled TQFT for the case of $S_\text{II}$.

First, we note that a generic anyon takes the form $x=e_1^{p_1} m_1^{q_1} e_2^{p_2} m_2^{q_2}$ where the subscripts $1,2$ label the first and second defects and $p_i,q_i\in\mathbb{Z}$. Trivial braiding with the condensed order-2 bosons $c_1=m_1^2$ and $c_2=e_2^2$ requires $p_1, q_2$ to be even. Furthermore, trivial braiding with the internal condensate $e_1^2 m_2^2$ requires $q_1$ and $p_2$ to have the same parity. Hence, we generally have that
\begin{equation}
    x^2=c_1^{q_1} c_2^{p_2}=\left(c_1 c_2\right)^{q_1} .
\end{equation}
Similar to above, we note that odd $q_1$ implies $x^2=c_1 c_2$ and hence no decoupled sector, since the latter necessarily implies that $x$ has non-trivial statistics with bulk magnetic strings. Furthermore, for even $q_1$, all possible anyons collectively have trivial braiding statistics. Hence, there is no decoupled sector for two copies. 

Let us now consider three copies. Presuming that $a_i$ and $b_i$ couple to electric and magnetic excitations in the bulk to the immediate left of SPT defect $i$, the explicit action is
\begin{equation}
    S_\text{II}^{\times n}=\int_{\mathcal{M}^3}\sum_{i=1}^n-\frac{1}{2\pi}a_ida_{i+1}+\sum_{i=2}^{n}\frac{2}{2\pi}b'_ida_i+\int_{\mathcal{M}_L^4}\frac{2}{2\pi}b_1'da_1+\int_{\mathcal{M}_R^4}\frac{2}{2\pi}b_{n+1}'da_{n+1},
\end{equation}
where $b_1'=b_1+B_1$, $b_{n+1}'=b_{n+1}+\bar{B}_n$ and $b_i'=b_i+\bar{B}_{i-1}+B_i$ for all other $i$. Applying the algorithm for $n=3$ yields 
\begin{equation}
    S_\text{II}^{\times 3}= \int_{\mathcal{M}^3} \frac{4}{2\pi} b_2' \wedge d b_3'-\frac{1}{2\pi}r \wedge d s-\frac{1}{2\pi}a_1 \wedge d a_4+\int_{\mathcal{M}_L^4}\frac{2}{2\pi} b_1'' \wedge d a_1+ \int_{\mathcal{M}_R^4}\frac{2}{2\pi}b_4'' \wedge d a_4,
\end{equation}
where $r=a_2+a_4-2 b_3'$, $s=a_3+a_1-2 b_2'$, $b_1''=b_1^{\prime}-b_3'+a_4$ and $b_4''=b_4^{\prime}-b_2'$. The gauge fields $b_1''$ and $b_4''$ are modified dressings for the endpoints of the bulk magnetic strings, which couple to $m_{3 \mathrm{D}}^{(1)} m_{3 \mathrm{D}}^{(3)} e_1 \bar{m}_2 e_3$ and $m_{3 \mathrm{D}}^{(4)} m_{3 \mathrm{D}}^{(2)} \bar{m}_1 \bar{e}_2 m_3$. On the other hand, we recall that $b_2'$ and $b_3'$ couple to $m_{3 \mathrm{D}}^{(2)} m_1 e_2$ and $m_{3 \mathrm{D}}^{(3)} m_2 e_3$, which have trivial statistics with the modified dressings of the bulk magnetic strings as well as all of the condensates, as illustrated in Figure \ref{fig:type-ii-spt}. To summarize, we have found that
\begin{equation}
    S_\text{II}^{\times3}=\mathcal{Z}_4S_\text{II},
\label{eq:type-II-fusion}
\end{equation}
where $\mathcal{Z}_4$ is the decoupled partition function for a $\mathbb{Z}_4$ gauge theory. Before proceeding, we note that, similar to the case of $S_{(\mathbb{Z}_4,\mathbb{Z}_2)}$, stacking type-II SPT defects yields a fracton phase, which is the twisted foliated fracton order described in \cite{Shirley:2019hcl}. As is consistent with Eq.~\eqref{eq:type-II-fusion}, the authors find that $\mathbb{Z}_4$ gauge theories may be disentangled from the $K$-matrix describing the fracton order, which is sometimes called \textit{exfoliation} \cite{SlagleFoliated21}.

\begin{figure}
    \centering
    \includegraphics[width=0.65\linewidth]{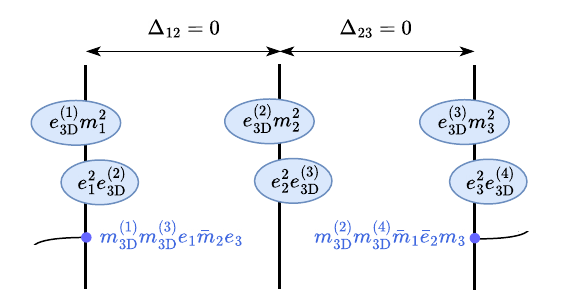}
    \caption{The condensates of type-II SPT defect $i$, which is between bulk toric codes $i$ and $i+1$, are $e_\text{3D}^{(i)}m_i^2$ and $e_\text{3D}^{(i+1)}e_i^2$. Fusing the defects means setting the distance between defects 1 and 2 ($\Delta_{12}$) as well as the distance between defects 2 and 3 ($\Delta_{23}$) to zero.  A decoupled theory couples to anyons that braid trivially with all of the condensates (blue circles), as well as the endpoints of bulk magnetic strings of the leftmost and rightmost bulk toric codes (strings indicated by thinner black lines and endpoints by blue dots). With the modified dressings, the endpoint of the former couples to $m_{3 \mathrm{D}}^{(1)} m_{3 \mathrm{D}}^{(3)} e_1 \bar{m}_2 e_3$, which has $\pi$-braiding statistics with $e_\text{3D}^{(1)}\sim m_1^2$, while the endpoint of the latter couples to $m_{3 \mathrm{D}}^{(4)} m_{3 \mathrm{D}}^{(2)} \bar{m}_1 \bar{e}_2 m_3$, which has $\pi$-braiding statistics with $e_\text{3D}^{(4)}\sim e_3^2$. Note that $m_\text{3D}^{(2)}$ and $m_\text{3D}^{(3)}$ are point excitations on the fused defect. Both $m_{3 \mathrm{D}}^{(2)} m_1 e_2$ and $m_{3 \mathrm{D}}^{(3)} m_2 e_3$ braid trivially with all the condensates and these endpoints, and hence define a decoupled $\mathbb{Z}_4$ gauge theory.}
    \label{fig:type-ii-spt}
\end{figure}

\subsection{Fusion rules for $S_e$} \label{sec:Se-fusion}

\subsubsection{$S_e\times S_e$} \label{sec:SexSe}

This is done explicitly in \cite{Roumpedakis:2022aik} for the 2+1d case using the appropriate analogue of Eq.~\eqref{eq:Se}. Following the same steps, and presuming that $b_{L,I,R}$ couple to magnetic excitations in the left, intermediate and right bulk toric codes, the fusion is 
\begin{align}
S_{{e}} \times S_{{e}}&= \frac{2}{2 \pi} \int_{\mathcal{M}^3}-\Phi_1 d\left(b_L-b_I\right)-\Phi_2 d\left(b_I-b_R\right)=\frac{2 }{2 \pi} \int_{\mathcal{M}^3}\Phi d b-\Phi_2d\left( b_L- b_R\right) ,
\label{eq:SexSe}
\end{align}
where $\Phi=\Phi_1-\Phi_2$ and $b=b_I-b_L$. As always, this can be understood as a unimodular transformation. In this case, $W\in GL(5,\mathbb{Z})$ is such that
\begin{equation}
    \boldsymbol{a}'=(W^{-1})^T\boldsymbol{a}=\begin{pmatrix}
        1 & -1 & 0 & 0 & 0 \\
        0 & 1 & 0 & 0 & 0 \\
        0 & 0 & 1 & 0 & 0 \\
        0 & 0 & -1 & 1 & 0 \\
        0 & 0 & 0 & 0 & 1
    \end{pmatrix} \begin{pmatrix}
        \Phi_1 \\ \Phi_2 \\ b_L \\ b_I \\ b_R
    \end{pmatrix}:=\begin{pmatrix}
        \Phi \\ \Phi_2 \\ b_L \\ b \\ b_R
    \end{pmatrix}
\end{equation}
The first term describes a decoupled $\mathbb{Z}_2$ gauge theory $\mathcal{Z}_2$ for a scalar and a two-form, while the second term describes another $S_e$ defect: $S_e\times S_e=\mathcal{Z}_\text{2}S_e$ where $\mathcal{Z}_2$ evaluates to 2 for the spatial torus shown in Figure \ref{fig:defects}. Alternatively, using Eq.~\eqref{eq:Se-higher-gauging}, we have
\begin{align}
    S_e\times S_e=\frac{2}{2\pi}\int_{\mathcal{M}^3}C_1(a-d\Phi_1) + C_2(a-d\Phi_2)=\frac{2}{2\pi}\int_{\mathcal{M}^3}C_1d\Phi+C(a-d\Phi_2),
\end{align}
where $\Phi=\Phi_2-\Phi_1$ and $C=C_1+C_2$, which is again consistent with $S_e\times S_e=\mathcal{Z}_2S_e$. In this case, the unimodular transformation $W\in GL(4,\mathbb{Z})$ is such that
\begin{equation}
    \boldsymbol{a}'=(W^{-1})^T\boldsymbol{a}=\left(\begin{array}{cccc}
-1 & 1 & 0 & 0 \\
0 & 1 & 0 & 0 \\
0 & 0 & 1 & 0 \\
0 & 0 & 1 & 1
\end{array}\right)\left(\begin{array}{l}
\Phi_1 \\
\Phi_2 \\
C_1 \\
C_2
\end{array}\right)=\begin{pmatrix}
    \Phi \\ \Phi_2 \\ C_1 \\ C
\end{pmatrix}
\end{equation}

\subsubsection{Fusion with gauged SET defects}

For a generic SET with $K$-matrix $K_0\oplus \begin{pmatrix} 0 & 1 \\ 1 & 0 \end{pmatrix}$ and $\mathbb{Z}_2$ symmetry enrichment, gauging the global symmetry yields a theory for which it is possible to express the $K_g$-matrix as
\begin{equation}
K_g=\left(\begin{array}{ccc}
K_0 & \boldsymbol{t} & 0 \\
\boldsymbol{t}^T & 2 s & 2 \\
0 & 2 & 0
\end{array}\right)
\label{eq:twisted}
\end{equation}
where the charge vector for the order-2 boson $c$ is $\boldsymbol\ell_c=(0,...,0,1,0)^T$, the charge vector for the symmetry flux $\varphi$ is $\boldsymbol\ell_\varphi=(0,...,0,1)^T$, $s\in\mathbb{Z}$ and $\boldsymbol{t}\in\mathbb{Z}^{\dim K_0}$. Assuming that $B$ couples to $\varphi$ and $A$ couples to $c$, the action for the condensation defect is then
\begin{align}
S_\text{gSET}^\text{cond}&=S_0+S_{\boldsymbol{t}}(A,\cdot)+\int_{\mathcal{M}^3} \frac{2s}{4\pi}A dA+\frac{2}{2\pi}B dA+\frac{2}{2\pi}C(a+A+d\phi)+\frac{2}{2\pi}\int_{\mathcal{M}^4}bda \nonumber \\ 
&= S_0+S_{\boldsymbol{t}}(-a,\cdot)+\frac{2s}{4\pi}\int_{\mathcal{M}^3}ada+\frac{2}{2\pi}\int_{\mathcal{M}^4}b' da ,
\label{eq:SgSET-cond}
\end{align}
where $S_0$ is the Chern-Simons action given in Eq.~\eqref{eq:CS-action} for $K_0$, $S_{\boldsymbol{t}}(A,\cdot)$ includes terms labeled by $\boldsymbol{t}$ in Eq.~\eqref{eq:twisted} and $b'=b-B\wedge\delta_{\mathcal{M}^3}$ following the standard unimodular transformation involving $b$.

Fusing $S_{\text{gSET}}^\text{cond}$ with $S_e$ then eliminates $S_{\boldsymbol{t}}(-a,\cdot)$ as well as the $Bda$ term. The former follows since all terms in $S_{\boldsymbol{t}}(-a,\cdot)$ become total derivative terms upon taking $a=d\psi$ for some scalar $\psi$. Hence, we have the general result that
\begin{equation}
    S_\text{gSET}^\text{cond}\times S_e=\mathcal{Z}_0S_e,
\end{equation}
where $\mathcal{Z}_0$ describes the Abelian topological order before global symmetry enrichment. This observation that the unenriched topological order can always be decoupled by fusing with $S_e$ can be understood as a consequence of the fact that $S_e$ corresponds to a gauged spontaneous symmetry-breaking (SSB) phase \cite{Barkeshli:2022wuz}. Namely, before gauging, $S_e$ neutralizes the symmetry enrichment.

As an explicit example, we have
\begin{equation}
    S_{(\mathbb{Z}_4,\mathbb{Z}_2)}\times S_e=\frac{2}{2\pi} \int_{\mathcal{M}^3}\left ( B+\frac{d\phi}{2} \right )dA+(a-d\phi)C=\mathcal{Z}_\text{TC}S_e.
\end{equation}
On a closed wall, $\frac{1}{2 \pi} \int d \phi \wedge d A$ is an integer multiple of $2 \pi$ by winding and flux quantization, and hence has a trivial contribution to the path-integral. Similarly, we have
\begin{equation}
    S_{U(1)_8}\times S_e=\frac{2}{2\pi}\int_{\mathcal{M}^3}\frac{1}{2}(A+d\phi)dA+(a-d\phi)C=\mathcal{Z}_{U(1)_2}S_e,
\end{equation}
where $U(1)_2$ is the chiral semion theory.

Finally, for the type-II SPT defect, fusing $S_e$ from either side yields:
\begin{equation}
    S_e\times S_\text{II}=S_{em}\quad\text{ and }\quad S_\text{II}\times S_e=S_{me}
\end{equation}
where $S_{ij}$ is a defect on which anyon $i\in\{e,m\}$ is condensed on the left and anyon $j\neq i$ is condensed on the right (see \cite{Roumpedakis:2022aik}). For example, we have 
\begin{equation}
    S_e\times S_\text{II}=-\frac{2}{2\pi}\int_{\mathcal{M}^3}\Phi db_L+\int_{\mathcal{M}^3}\frac{2}{2\pi}\bar{B}da_R+\int_{\mathcal{M}_L^4}\frac{2}{2\pi}b_Lda_L+\int_{\mathcal{M}_R^4}\frac{2}{2\pi}b_Rda_R,
\end{equation}
where the first term enforces $a_L|_{\mathcal{M}^3}=d\Phi$ and the second term enforces $b_R|_{\mathcal{M}^3}=d\bar{B}$. Hence, bulk electric excitations for the left toric code and bulk magnetic excitations for the right toric code are condensed, as described in Section \ref{sec:SeSm}. Similar to above, this can be understood as a consequence of the fact that stacking a type-II $\mathbb{Z}_2^{(L)}\times \mathbb{Z}_2^{(R)}$ SPT with a $\mathbb{Z}_2^{(L)}$ SSB breaks the $\mathbb{Z}_2^{(L)}$ symmetry. Therefore, $S_e\times S_\text{II}$ can be obtained from gauging the product of a $\mathbb{Z}_2^{(L)}$ SSB phase and a $\mathbb{Z}_2^{(R)}$ paramagnet, which is $S_e\times S_m$.

\subsection{Fusion rules for $S_m$} \label{sec:Sm-fusion}

\subsubsection{$S_m\times S_m$}

Following the appropriate analogue of Section \ref{sec:SexSe}, it is straightforward to show that 
\begin{equation}
    S_m\times S_m=\mathcal{Z}_\text{TC}S_m.
\end{equation}
where the decoupled toric code partition function $\mathcal{Z}_\text{TC}$ evaluates to 4 for the spatial torus shown in Figure \ref{fig:defects}. The operator algebras of $\mathcal{Z}_2$ in the self-fusion of $S_e$ and $\mathcal{Z}_\text{TC}$ in the self-fusion of $S_m$ are shown and described in Figure \ref{fig:defects}.

\begin{figure}
    \centering
    \includegraphics[width=0.8\linewidth]{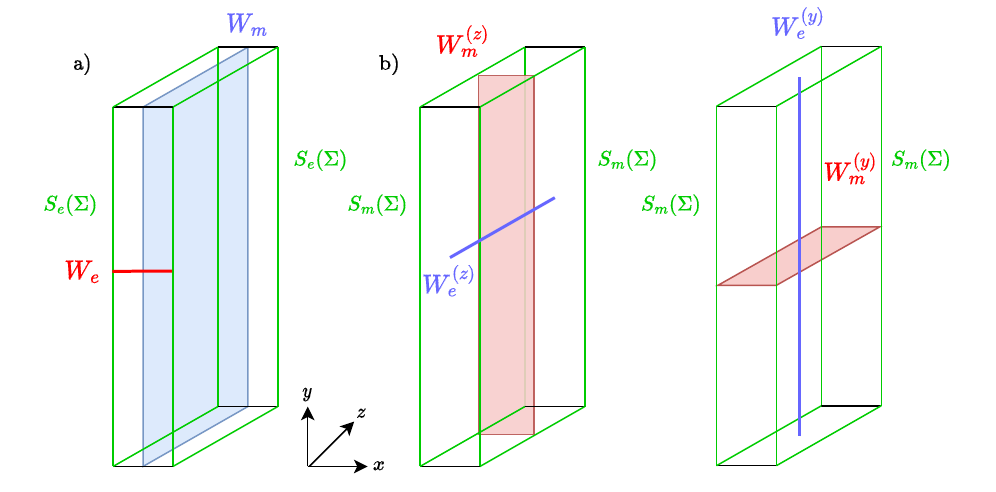}
    \caption{Topological sectors for the decoupled 2+1d $\mathbb{Z}_2$ gauge theories in $S_e\times S_e$ and $S_m\times S_m$. $W_e$ is the line operator for the gauge field $a$, which couples to $e_\text{3D}$ particles. $W_m$ is the surface operator for the gauge field $b$, which couples to $m_\text{3D}$ strings. a) The factor of 2 in $S_e(\Sigma)\times S_e(\Sigma)=2S_e(\Sigma)$ refers to 2 distinct topological sectors, which differ by the presence of the non-contractible sheet $W_m$ (generated by expanding an $m_\text{3D}$-string) in one basis, and by the presence of the non-contractible line $W_e$ (generated by transporting an $e_\text{3D}$ particle from one defect to the other) in the other basis. b) The factor of 4 in $S_m(\Sigma)\times S_m(\Sigma)=4S_m(\Sigma)$ refers to 4 distinct topological sectors, which differ by the presence of the non-contractible sheets $W_m^{(z)}$ and $W_m^{(y)}$ in one basis, and by the non-contractible lines $W_e^{(z)}$ and $W_e^{(y)}$ in the other basis.}
    \label{fig:defects}
\end{figure}

\subsubsection{Fusion with gauged SET defects}

Here, we verify that a transparent gauged SET defect $S_\text{gSET}^\text{cond}$ as defined in Eq.~\eqref{eq:SgSET-cond} satisfies $S_m\times S_\text{gSET}^\text{cond}\times S_m=\mathcal{Z}_\text{gSET}S_m$ where $\mathcal{Z}_\text{gSET}$ is the gauged SET order before condensation. Generally, we have that
\begin{align}
S_m\times S_\text{gSET}^\text{cond} \times S_m&=S_0+S_t(A,\cdot)+\int_{\mathcal{M}^3}\frac{2s}{4\pi}AdA+\frac{2}{2\pi}BdA \\
&+\int_{\mathcal{M}^3}\frac{2}{2\pi}C_2(a_2+A+d\phi_2)+\frac{2}{2\pi}C_3(a_3+A+d\phi_3) \\
&+\frac{2}{2\pi}\int_{\mathcal{M}_L^4}b_1da_1+\frac{2}{2\pi}\int_{\mathcal{M}_R^4}b_4da_4+\frac{2}{2\pi}\int_{\mathcal{M}^3}b_2da_2+b_3da_3 \\
&+\frac{2}{2\pi}\int_{\mathcal{M}^3}g_{12}d(a_1-a_2)+g_{34}d(a_3-a_4),
\end{align}
where the 4-dimensional manifolds $\mathcal{M}_{L,R}^4$ exist to the left and right of the 3-dimensional defect at $\mathcal{M}^3$ respectively, with $\partial\mathcal{M}_L^4=\overline{\partial\mathcal{M}_R^4}=\mathcal{M}^3$. Here, $b_{1,4}$ and $a_{1,4}$ couple to magnetic strings and electric particles of the leftmost and rightmost toric codes, respectively, while $b_{2,3}$ and $a_{2,3}$ couple to magnetic strings and electric particles of the bulk toric codes between the $S_m$ defects and $S_\text{gSET}^\text{cond}$. Upon fusing the defects, the magnetic strings of the intermediate toric codes become magnetic point excitations on $\mathcal{M}^3$, and $b_2$ and $b_3$ are now 1-forms that couple to these point excitations. Integrating out $C_2$ and $C_3$ gives $a_2=a_3=-A$. As a result, we may write
\begin{align}
    S_m\times S_\text{gSET}^\text{cond} \times S_m&=S_0+S_t(A, \cdot)+\int_{\mathcal{M}^3}\frac{2 s}{4 \pi} A d A+\frac{2}{2 \pi} B_{\mathrm{eff}} d A \\
    &+\frac{2}{2\pi}\int_{\mathcal{M}_L^4}b_1da_1+\frac{2}{2\pi}\int_{\mathcal{M}_R^4}b_4da_4+\frac{2}{2\pi}\int_{\mathcal{M}^3}g_{12}da_1-g_{34}da_4 ,\label{eq:g12g34}
\end{align}
where $B_\text{eff}=B-b_2-b_3+g_{12}-g_{34}$ and we used the change of variables 
\begin{equation}
    \left(\begin{array}{c}
B_{\mathrm{eff}} \\
b_2 \\
b_3 \\
g_{12} \\
g_{34}
\end{array}\right)=\left(\begin{array}{ccccc}
1 & -1 & -1 & 1 & -1 \\
0 & 1 & 0 & 0 & 0 \\
0 & 0 & 1 & 0 & 0 \\
0 & 0 & 0 & 1 & 0 \\
0 & 0 & 0 & 0 & 1
\end{array}\right)\left(\begin{array}{c}
B \\
b_2 \\
b_3 \\
g_{12} \\
g_{34}
\end{array}\right) .
\end{equation}
The final terms in Eq.~\eqref{eq:g12g34} give $b_1|_{\mathcal{M}^3}=-dg_{12}$ and $b_4|_{\mathcal{M}^3}=-dg_{34}$, which imply that 't Hooft membranes from both the left and right may terminate on the defect. Hence, the final result is 
\begin{equation}
    S_m\times S_\text{gSET}^\text{cond} \times S_m=\mathcal{Z}_\text{gSET}S_m
\end{equation}
Regarding the type-II SPT defect, we have
\begin{align}
    S_m\times S_\text{II}\times S_m&=\frac{2}{2 \pi}\int_{\mathcal{M}^3} g_{12} d\left(a_1-a_2\right)-\frac{1}{2}a_2da_3+g_{34} d\left(a_3-a_4\right) \\
    &+\frac{2}{2\pi}\int_{\mathcal{M}_L^4}b_1da_1+\frac{2}{2\pi}\int_{\mathcal{M}_R^4} b_4da_4+\frac{2}{2\pi}\int_{\mathcal{M}^3}b_2'da_2+b_3'da_3,
\end{align}
where $b_2'=b_2+B$ and $b_3'=b_3+\bar{B}$. As it stands, the corresponding $K$-matrix is non-invertible due to redundant degrees of freedom. We may perform a unimodular transformation such that the entries for $g_{12}$ and $g_{34}$ in the new $K$-matrix are zero, and the fields $b_2$ and $b_3$ map to $\tilde{b}_2=b_2'-g_{12}$ and $\tilde{b}_3=b_3'+g_{34}$. Then, applying the algorithm in Section \ref{sec:algorithm} to $\ker(\boldsymbol\ell^T_{a_1}K^{-1})\cap\ker(\boldsymbol\ell^T_{a_4}K^{-1})$ instead of $\ker(\boldsymbol\ell_b^TK^{-1})$ yields a decoupled $\mathbb{Z}_4$ gauge theory, which couples to $\tilde{b}_2$ and $\tilde{b}_3$. Note that the same approach can be implemented for the transparent defects. Hence, the final result is
\begin{equation}
    S_m \times S_{\mathrm{II}} \times S_m=\mathcal{Z}_4 S_m,
\end{equation}
where $\mathcal{Z}_4$ is the partition function for the decoupled $\mathbb{Z}_4$ gauge theory.

\section{Conclusion}

In this work, we introduced a field-theoretic framework for codimension-one condensation defects in the 3+1d $\mathbb{Z}_2$ toric code. The defects we study support 2+1d Abelian topological orders and include both transparent and non-transparent examples with respect to the bulk electric charge. Generally, the transparent defects are constructed by gauging an Abelian $\mathbb{Z}_2$ SET and condensing its order-two gauge charge with the bulk electric charge, while non-transparent defects are constructed by condensing two distinct order-2 bosons of the gauged Abelian $\mathbb{Z}_2$ SET with left and right bulk charges. As explicit examples, we considered defects generated by condensing order-2 bosons of gauged $\mathbb{Z}_2$ symmetry-enriched $\mathbb{Z}_2$ toric code, double semion and chiral semion topological orders. We then identified an algorithm for deriving the decoupled 2+1d TQFTs that arise from the fusion of such defects, which simply requires the $K$-matrix of the fused theory. Applied to the examples here, the algorithm recovers toric-code and double-semion factors in the non-chiral and transparent examples, finds the three-fermion factor in a three-fold fusion of the chiral defect, and detects the $\mathbb{Z}_4$ toric-code factor in three-fold fusion of the type-II SPT defect. We also derived the general fusion rules for the transparent SET defects as well as the type-II SPT defect with $S_e$ and $S_m$. While our work focused on the $\mathbb{Z}_2$ toric code, our formalism can straightforwardly be applied to other Abelian topological orders in 3+1d. There are many interesting generalizations to explore for future work, including non-Abelian surface topological orders, non-Abelian bulk gauge theories and defects that arise from SETs with anyon permutation.

An important longer-term question is how this concrete description fits into the fusion-$3$-category of defects of a $3+1$-dimensional topological order \cite{Kong:2020defects}.  Our $K$-matrix construction supplies explicit representatives of codimension-one objects and computes their fusion coefficients as decoupled TQFTs.  A comparison with the categorical framework should identify the corresponding equivalence relations, codimension-two morphisms, and associativity data, and determine which aspects of the infinite Abelian family are visible intrinsically in the fusion $3$-category.  Such a comparison should also provide a natural route beyond the Abelian setting.

There is much to be explored in the realm of fracton phases, both with regards to the study of condensation defects in fracton topological orders, and the utility of the classification discussed here to constructions of fracton phases via defect networks. Regarding the latter, as mentioned above, foliating the $(\mathbb{Z}_4,\mathbb{Z}_2)$ defect creates a hybrid fracton order \cite{HybridFracton,Hsin21Foliated} while foliating the type-II SPT defect creates a twisted foliated fracton order \cite{Shirley:2019hcl}, and the study of fracton phases generated from foliating condensation defects that belong to the classification introduced here remains an interesting future direction. Higher categorical data will be needed to construct the most general types of fracton order using defect networks~\cite{Aasen:2020nwm}.

It also remains an interesting future direction to explore alternative UV completions of these condensation defects. One natural proposal for a completion of $S_e$, which we leave a careful check of for future work, is a domain wall of a real scalar on which an odd-charge complex Higgs field condenses, in addition to a charge-2 Higgs field which enforces a $\mathbb{Z}_2$ gauge theory in the 3+1d bulk. Domain walls and cosmic strings are of general interest in early-universe phase transitions and gravitational waves \cite{Kibble:1976sj,Hiramatsu:2013qaa,Auclair:2019wcv}, and it would be interesting to explore the implications of such defects in these settings.

\section*{Acknowledgments}

We would like to thank Prateek Agrawal, Xie Chen, Nathaniel Craig, Jacob Hauser, Wenjie Ji, Marius Kongsore, Ho Tat Lam, Ananth Malladi, Salvatore Pace, Shu-Heng Shao and Kevin Slagle for useful discussions. The figures in this paper were generated using diagrams.net \cite{drawio}. Part of this work was completed during the KITP program “Generalized Symmetries in Quantum Field Theory: High Energy Physics, Condensed Matter, and Quantum Gravity,” which is supported in part by Grant No. NSF PHY-2309135 to the KITP. We used OpenAI's \texttt{GPT 6 Astra} to assist with editing and auditing drafts, with all outputs verified independently by the authors.



\appendix

\section{Details on condensation} \label{app:condensation-details}

This appendix is intended to provide clarification and supporting arguments on the claims of Section \ref{sec:SeSm}. In Appendix \ref{app:duality-chains}, we review the duality chain of the $\mathbb{Z}_p$ BF theory and the Goldstone actions that descend from 0-form and 1-form Abelian-Higgs models, from which it is clear that $a$ and $b$ are discrete $\mathbb{Z}_p$ gauge fields. We then clarify the statement that closed Wilson lines and 't Hooft membranes measure $\mathbb{Z}_p$ flux and $\mathbb{Z}_p$ charge, from which it follows that the equations of motion of $S_e$ and $S_m$ are consistent with the confinement of flux and charge, respectively. In Appendix \ref{app:lattice}, we show that all of our observations are consistent with the behaviour of the Wilson and 't Hooft operators at the level of the lattice.

\subsection{Duality chain of Abelian-Higgs models} \label{app:duality-chains}

It is well-known that the IR theory of a charge-$p$ Abelian-Higgs model is a $\mathbb{Z}_p$ gauge theory \cite{Banks:2010zn,Brennan:2023mmt}. This refers to a theory with the Lagrangian
\begin{equation}
    \mathcal{L}=\left(d \Phi-i p a \Phi\right)^\dagger \wedge \star\left(d \Phi-i p a \Phi\right)+\frac{1}{2 g^2} da \wedge \star da-V(\Phi)
\end{equation}
where $a$ is a 1-form $U(1)$ gauge field and the potential $V(\Phi)$ is such that $\Phi$ condenses as $\langle |\Phi| \rangle =v$, which spontaneously breaks the $U(1)$ gauge symmetry down to a discrete $\mathbb{Z}_p$ symmetry. If $\varphi$ is the corresponding Goldstone mode such that $\Phi=ve^{i\varphi}$, then below the energy scale $v$, the resulting action is simply
\begin{equation}
    \mathcal{L}=v^2\left(d \varphi-p a\right) \wedge \star\left(d \varphi-p a\right)+\frac{1}{2 g^2} da \wedge \star da .
\label{eq:undualized}
\end{equation}
Dualizing the scalar $\varphi$ then yields
\begin{equation}
    \mathcal{L}=\frac{1}{16\pi^2v^2} d b \wedge \star d b+\frac{i p}{2 \pi} b \wedge da+\frac{1}{2 g^2} da \wedge \star da .
\label{eq:dualized}
\end{equation}
where $b$ is a 2-form $U(1)$ gauge field. In the low-energy limit ($v\rightarrow\infty$), we simply end up with the $\mathbb{Z}_p$ BF theory (second term in Eq.~\eqref{eq:dualized}). A characteristic feature of the $\mathbb{Z}_p$ BF theory is that the Wilson lines for $a$ and 't Hooft membranes for $b$ are valued in $\mathbb{Z}_p$. From Eq.~\eqref{eq:undualized}, we see that this is enforced for the Wilson line since taking $v\rightarrow\infty$ implies that $a=\frac{1}{p}d\varphi$. Namely, since $\varphi\sim\varphi+2\pi$, we have that $\oint_\gamma d\varphi=2\pi n_\gamma$ for $n_\gamma\in\mathbb{Z}$, and hence that the Wilson line is valued in $\mathbb{Z}_p$:
\begin{equation}
    W_e(\gamma)=\exp\left (i\oint_\gamma a \right )=\exp \left ( \frac{2\pi in_\gamma}{p} \right )
\end{equation}
A Wilson line $W_e(\gamma)$ counts the magnetic strings piercing $\mathcal{S}$ for $\partial\mathcal{S}=\gamma$. In other words, a string that couples to $b$ corresponds to a $(2\pi/p)$-flux string for $a$. To see this, note that with a minimal coupling term $b\wedge j_m$ and $j_m=\delta_2(\Sigma_m)$, varying $b$ yields
\begin{equation}
\frac{p}{2 \pi} d a+j_m=0\Rightarrow  \oint_{\gamma}a=\int_\mathcal{S} d a=-\frac{2\pi}{p}\#(\Sigma_m,\mathcal{S})=-\frac{2\pi}{p}\text{Lk}(\Sigma_m,\gamma)
\end{equation}
Hence, the condition $a=d\chi$ for some new compact scalar $\chi\sim\chi+2\pi$ implies that flux is confined, since it trivializes the Wilson line.

A similar story holds for the 't Hooft membrane. We may consider a charge-$p$ 1-form Abelian-Higgs model, for which the corresponding action is \cite{Iqbal:2021rkn}
\begin{equation}
    S_0=\mathcal{N} \int[d C]\left(\frac{1}{2 L[C]} \oint_C d s \frac{D \psi^{\dagger}[C]}{\delta \sigma_{\mu \nu}(s)} \frac{D \psi[C]}{\delta \sigma^{\mu \nu}(s)}+V\left(\psi^{\dagger}[C] \psi[C]\right)\right)
\end{equation}
where $[dC]$ is a functional integral over closed curves, $\delta/\delta\sigma^{\mu\nu}$ is the area derivative \cite{Migdal:1983qrz,Makeenko:1980vm,Polyakov:1980ca} (see Eq. 15 of \cite{Iqbal:2021rkn}), $\psi[C]$ is a map from the space of closed curves to $\mathbb{C}$, and the covariant derivative is
\begin{equation}
    \frac{D \psi[C]}{\delta \sigma^{\mu\nu}(s)}=\left(\frac{\delta}{\delta \sigma^{\mu\nu}(s)}-i p b_{\mu\nu}\left(x_C(s)\right)\right) \psi[C]
\end{equation}
where $x_C(s)$ parameterizes $C$. In other words, $\psi[C]$ has charge $p$ under the 2-form gauge field $b$, and the corresponding gauge transformation is $\psi[C] \rightarrow \psi[C] e^{i p \int_C \Lambda}$ and $b(x) \rightarrow b+d \Lambda$ for the 1-form gauge parameter $\Lambda$. The potential $V(\psi^\dagger\psi)$ is such that $\psi$ condenses as
\begin{equation}
    \psi[C]=\tilde{v}\exp\left(i\int_C \beta\right)
\end{equation}
where $\beta$ may be interpreted as the 1-form analogue of the Goldstone mode. Then, below the energy scale $\tilde{v}$, the resulting action is
\begin{equation}
    S=\tilde{v}^2\int(d\beta-pb)\wedge\star (d\beta-pb)
\label{eq:undualized-1-form}
\end{equation}
Similar to above, dualizing the 1-form $\beta$ yields
\begin{equation}
    \mathcal{L}=\frac{1}{16 \pi^2 \tilde{v}^2} d a \wedge \star d a+\frac{i p}{2 \pi} \ b \wedge d a .
\end{equation}
Again, in the low-energy limit $\tilde{v}\rightarrow\infty$, we simply end up with the $\mathbb{Z}_p$ BF theory. Now we see that, following Eq.~\eqref{eq:undualized-1-form}, the 't Hooft membranes for $b$ are valued in $\mathbb{Z}_p$, since taking $\tilde{v}\rightarrow\infty$ implies that $b=\frac{1}{p}d\beta$. Namely, since $\beta$ is a compact $U(1)$ gauge field and hence $\oint_\Sigma d\beta=2\pi n_\Sigma$ for $n_\Sigma\in\mathbb{Z}$, it follows that 
\begin{equation}
    W_m(\Sigma)=\exp\left(i\oint_\Sigma b\right) =\exp\left(\frac{2\pi i n_\Sigma}{p}\right).  
\end{equation}
A 't Hooft membrane $W_m(\Sigma)$ measures the total electric $\mathbb{Z}_p$ charge contained within $\mathcal{V}$ for $\partial\mathcal{V}=\Sigma$. To see this, note that with a minimal coupling term $a\wedge j_e$ and $j_e=\delta_3(\mathcal{C}_e)$, it is clear that varying $a$ yields
\begin{equation}
\frac{p}{2 \pi} d b+j_e=0\Rightarrow  \oint_{\Sigma}b=\int_\mathcal{V} d b=-\frac{2\pi}{p}\#(\mathcal{C}_e,\mathcal{V})=-\frac{2\pi}{p}\text{Lk}(\mathcal{C}_e,\Sigma)
\end{equation}
Hence, the condition $b=dg$ for a new $U(1)$ gauge field $g$ implies that charge is confined, since it trivializes the 't Hooft membrane.

Note that, it is straightforward to show that a non-trivial linking between a magnetic worldsheet $\Sigma_m$ and electric worldline $\mathcal{C}_e$ induces a $\mathbb{Z}_p$ phase in the path integral. The useful property is that, given a $d$-dimensional spacetime and an $n$-dimensional submanifold $\mathcal{N}$, we have\footnote{See Appendix B of \cite{Chen:2015gma} for a nice review of delta-function forms.}
\begin{equation}
    \delta_{d-n+1}(\partial\mathcal{N})=(-1)^{d-n+1}d\delta_{d-n}(\mathcal{N}),
\label{eq:DFST}
\end{equation}
which follows from Stokes' theorem. Hence, it follows that, given $j_e=-\frac{p}{2\pi}db=\delta_3(\mathcal{C}_e)$, we have that $b=\frac{2\pi}{p}\delta_2(\mathcal{S}_e)$ where $\partial\mathcal{S}_e=\mathcal{C}_e$.\footnote{$b$ can also include a closed 2-form, however, this simply contributes a vanishing total derivative term in the action.} Then, given $j_m=-\frac{p}{2\pi}da=\delta_2(\Sigma_m)$, we have that Eq.~\eqref{eq:SBF} evaluates to
\begin{equation}
    S_\text{BF}=-\frac{2\pi}{p}\int \delta_2(\mathcal{S}_e)\wedge\delta_2(\Sigma_m)=-\frac{2\pi}{p}\#(\mathcal{S}_e,\Sigma_m)=-\frac{2\pi}{p}\text{Lk}(\mathcal{C}_e,\Sigma_m)
\end{equation}

\subsection{Lattice model} \label{app:lattice}

The observations of Section \ref{sec:SeSm} are consistent with observations at the level of the lattice. The toric code Hamiltonian is given by \cite{Kitaev:1997wr}: 
\begin{equation}
    H_{\text{TC}}=- \sum_p P_p- \sum_s S_s
\label{eq:TC}
\end{equation}
where $P_p=\prod_{\ell \in p} \sigma_{\ell}^z$ and $S_s=\prod_{\ell \in s} \sigma_{\ell}^x$ are the standard plaquette and star operators, and $\mathbf{\sigma}$ describes spin-$1 / 2$ degrees of freedom on the links of a periodic cubic lattice. Negative parity plaquette operators correspond to $\mathbb{Z}_2$ flux excitations while negative parity vertex operators correspond to $\mathbb{Z}_2$ charge excitations. Hence, as described in \cite{Tantivasadakarn:2023zov}, a defect on which $\mathbb{Z}_2$ charge is condensed may be obtained by replacing vertex operators with $\sigma_\ell^z$ operators along that defect. Before inserting such a defect: $\langle \sigma_\ell^z\rangle=\langle \sigma_\ell^x\rangle=0$ for all $\ell$. After inserting the defect on a surface $\mathcal{S}$, it is clear that $\langle \sigma_\ell^z\rangle=1$ for all $\ell\in\mathcal{S}$. Hence, the Wilson line for the $\mathbb{Z}_2$ charge and a contour $\mathcal{C}_e$, which is given by 
\begin{equation}
    W_{\mathcal{C}_e}=\prod_{\ell \in \mathcal{C}_e} \sigma_{\ell}^z,
\end{equation}
evaluates to 1 if it is strictly defined on the defect, which is consistent with the observations of Section \ref{sec:SeSm}. One can also verify that the two endpoints of a bulk Wilson line may terminate on the defect without modifying the vertex stabilizer mappings given in Equation 8 of \cite{Tantivasadakarn:2023zov}. Finally, as in the continuum case, the fact that closed Wilson lines defined strictly on the defect evaluate to one implies that no flux may permeate the defect. Namely, as a discrete analogue of Stokes' theorem, we may write
\begin{equation}
    W_{\mathcal{C}_e}=\prod_{\ell\in\mathcal{C}_e}\sigma_\ell^z=\prod_{p\in \mathcal{S}_e} P_p
\label{eq:W-lattice}
\end{equation}
where $\partial\mathcal{S}_e=\mathcal{C}_e$ for a closed contour $\mathcal{C}_e$. Hence, since $\langle W_{\mathcal{C}_e}\rangle=1$ for all closed $\mathcal{C}_e$ defined strictly on $\mathcal{S}$, and $\mathbb{Z}_2$ fluxes correspond to negative parity plaquettes, no $\mathbb{Z}_2$ flux can exist on $\mathcal{S}$.

Similar statements hold for a surface defect on which $\mathbb{Z}_2$ flux is condensed. Such a defect is obtained by replacing plaquette operators with $\sigma_\ell^x$ operators along that defect. On a closed membrane $\tilde{\mathcal{S}}_m$ on the dual lattice, the lattice 't Hooft membrane operator is given by
\begin{equation}
    W_{\tilde{\mathcal{S}}_m}=\prod_{\ell\in\tilde{\mathcal{S}}_m}\sigma_\ell^x=\prod_{s\in\tilde{\mathcal{V}}_m}S_s
\label{eq:V-lattice}
\end{equation}
where $\partial\tilde{\mathcal{V}}_m=\tilde{\mathcal{S}}_m$. Then, $\langle W_{\tilde{\mathcal{S}}_m} \rangle=1$ for all closed $\tilde{\mathcal{S}}_m$ defined strictly on the defect implies that the defect may not contain any $\mathbb{Z}_2$ charge.\footnote{The defect must have sufficient thickness in order for one to be able to define charge in the defect.} To summarize, the physics of $S_e$ is encoded by the Wilson line, which transports $\mathbb{Z}_2$ charge and measures $\mathbb{Z}_2$ flux, while the physics of $S_m$ is encoded by the 't Hooft membrane, which transports $\mathbb{Z}_2$ flux and measures $\mathbb{Z}_2$ charge. The observations are consistent with the fact that condensing $\mathbb{Z}_2$ charge confines $\mathbb{Z}_2$ flux and vice versa.

Finally, note that, following \cite{Slagle:2017wrc}, the mapping between the lattice Wilson lines and 't Hooft membranes described above and the corresponding operators in the continuum can be made explicit by first taking
\begin{equation}
    \sigma_\ell^x=e^{iE_\ell}\quad\text{ and } \quad \sigma_\ell^z=e^{iA_\ell}
\end{equation}
where $E_\ell$ and $A_\ell$ are conjugate electric field and vector potential variables, which can assume values $0,\pi$ mod $2\pi$. It is straightforward to check that $S_s=-1$ corresponds to non-trivial $\mathbb{Z}_2$ charge measured by divergence of the electric field $E_\ell$, while $P_p=-1$ corresponds to non-trivial $\mathbb{Z}_2$ flux measured by the vector potential $A_\ell$. The mapping between these $\mathbb{Z}_2$ variables and the fields $a_\mu$ and $b_{\mu\nu}$ of Eq.~\eqref{eq:SBF} can be made explicit by noting that the BF theory may be realized as \cite{Slagle:2017wrc}
\begin{equation}
    \mathcal{L}=\frac{2}{2\pi}E^i\partial_tA_i+\frac{2}{2\pi}A^0\partial_iE^i+\frac{2}{2\pi}E_{0i}\epsilon^{0ijk}\partial_jA_k
\end{equation}
with the field re-definitions $a_\mu=A_\mu$, $b_{0i}=E_{0i}$ and $b_{ij}=\epsilon_{0ijk}E^k$. The first term enforces that $E$ and $A$ are conjugate while the second and third terms enforce equations of motion for the charge and flux densities. From this, the correspondence between the line and membrane operators of the lattice and continuum is clear.

\section{Conditions for $GL(N,\mathbb{Z})$ decoupling} \label{app:algorithm}

Here, we review the conditions that must be satisfied in order for $X$ to admit a unimodular completion that generates a decoupled TQFT, following the algorithm described in Section \ref{sec:algorithm}. To summarize, the conditions are:
\begin{enumerate}
    \item The Smith decomposition of $X$ must satisfy Eq.~\eqref{eq:UXV}.
    \item $m_i$ described in Section \ref{sec:algorithm} must be valued in $\mathbb{Z}^d$ for all $i$.
\end{enumerate}
In the discussion below, $K$ must be replaced with $K_\text{ext}$ if enlargement is used.

\subsection{Smith decomposition}

We show that a unimodular completion of $X$ exists if and only if the Smith decomposition of $X$ is that of Eq.~\eqref{eq:UXV}.

\begin{proof}
    $(\Leftarrow)$: Assume that Eq.~\eqref{eq:UXV} holds. Then, for some $(N-d)\times N$ matrix $B$, we have that
\begin{equation}
    V^{-1}=\begin{pmatrix}
        UX \\ B
    \end{pmatrix} \Rightarrow P=\left(\begin{array}{cc}
U^{-1} & 0 \\
0 & \mathbb{1}_{N-d}
\end{array}\right)V^{-1}=\binom{X}{B}
\end{equation}
It is clear that $P$ is unimodular since $U$ and $V$ are unimodular.

$(\Rightarrow)$: Assume that the $N\times N$ matrix $P$ whose first $d$ rows are $X$ is $GL(N,\mathbb{Z})$. It is clear that
\begin{equation}
    X=\begin{pmatrix}
\mathbb{1}_d & 0_{d \times(N-d)}
\end{pmatrix} P,
\end{equation}
Since $P$ is unimodular, we can take $U=\mathbb{1}_d$ and $V=P^{-1}$, which gives
\begin{equation}
    U X V=\begin{pmatrix}
\mathbb{1}_d & 0_{d \times(N-d)}
\end{pmatrix} P P^{-1}=\begin{pmatrix}
\mathbb{1}_d & 0_{d \times(N-d)}
\end{pmatrix} .
\end{equation}
\end{proof}

\subsection{$m_i$ must be integer-valued} \label{app:integrality-constraint}

Let us first show that $P'(c_i\rightarrow z_i)$ is $GL(N,\mathbb{Z})$ if and only if $m_i\in\mathbb{Z}^d$. 

\begin{proof}
    $(\Rightarrow)$: Assume that $P'\in GL(N,\mathbb{Z})$, such that $z_i=c_i-m_i^TX$ is integral. Then we have that
\begin{equation}
    z_i P^{-1}=\begin{pmatrix}
        -m_i^T & e_i^T
    \end{pmatrix} \in \mathbb{Z}^{N},
\end{equation}
where $e_i$ selects the row that contains $c_i$, since $P^{-1}$ is also integral. Hence, it follows that $m_i\in\mathbb{Z}^d$.

$(\Leftarrow)$: If $m_i\in\mathbb{Z}^d$ then the replacement $c_i\mapsto z_i=c_i-m_i^TX$ preserves the property that $P$ is $GL(N,\mathbb{Z})$, since such a row operation preserves the determinant.

\end{proof}

Next, let us show that if there is at least one $i$ for which $m_i$ has a fractional entry, then there exists no other orthogonal unimodular completion of $X$ that generates a decoupled theory. To see this, let us consider another unimodular completion of $X$
\begin{equation}
    \widetilde{P}=\left(\begin{array}{c}
X \\
\tilde{c}_1 \\
\vdots \\
\tilde{c}_{N-d}
\end{array}\right) \in G L(N, \mathbb{Z})
\end{equation}
We can show that it must be the case that $P'(\tilde{c}_i\rightarrow\tilde{z}_i)$ is also not unimodular. Namely, since $P$ and $\tilde{P}$ are unimodular, their rows form an integral basis for $\mathbb{Z}^{N}$. This means that there exists $a_i\in\mathbb{Z}^d$ and integer coefficients $b_{ij}$ for which
\begin{equation}
    c_i=a_{i}^TX+\sum_jb_{ij}\tilde{c}_j
\end{equation}
Now, let us assume that $P'(\tilde{c}_i\rightarrow\tilde{z}_i)$ is unimodular and show that this yields a contradiction. We have $\tilde{z}_i=\tilde{c}_i-\tilde{m}_i^TX$ which implies that
\begin{equation}
    c_i=\underbrace{\left ( a_{i}^T+\sum_jb_{ij}\tilde{m}_j^T \right )}_{m_i^T}X+\underbrace{\sum_{j}b_{ij}\tilde{z}_j}_{z_i}
\label{eq:cizi-app-b}
\end{equation}
Hence, the assumption that $\tilde{m}_i\in\mathbb{Z}^d$ would yield a contradiction, since we showed that $m_i\in\mathbb{Z}^d$ holds if and only if $P'\in GL(N,\mathbb{Z})$.\footnote{Taking the transpose of both sides of Eq.~\eqref{eq:cizi-app-b} gives
\begin{equation}
    X K^{-1} c_i^T=\underbrace{X K^{-1} X^T}_Q\left(a_i+\sum_j b_{i j} \tilde{m}_j\right)+\sum_j b_{i j} \underbrace{X K^{-1} \tilde{z}_j^T}_0 .
\end{equation}
This yields $Q m_i=Q\left(a_i+\sum_j b_{i j} \tilde{m}_j\right)$ recalling the definition of $m_i$. Then multiplying both sides by $Q^{-1}$ gives $m_i=a_i+\sum_j b_{i j} \tilde{m}_j$.}

\bibliography{SciPostPhys.bib}

@article{Fradkin:1978dv,
    author = "Fradkin, Eduardo H. and Shenker, Stephen H.",
    title = "{Phase Diagrams of Lattice Gauge Theories with Higgs Fields}",
    reportNumber = "SLAC-PUB-2238",
    doi = "10.1103/PhysRevD.19.3682",
    journal = "Phys. Rev. D",
    volume = "19",
    pages = "3682--3697",
    year = "1979"
}

@article{Somoza:2020jkq,
    author = "Somoza, Andr{\'e}s M. and Serna, Pablo and Nahum, Adam",
    title = "{Self-Dual Criticality in Three-Dimensional Z2 Gauge Theory with Matter}",
    eprint = "2012.15845",
    archivePrefix = "arXiv",
    primaryClass = "cond-mat.stat-mech",
    doi = "10.1103/PhysRevX.11.041008",
    journal = "Phys. Rev. X",
    volume = "11",
    number = "4",
    pages = "041008",
    year = "2021"
}

@article{McGreevy:2022oyu,
    author = "McGreevy, John",
    title = "{Generalized Symmetries in Condensed Matter}",
    eprint = "2204.03045",
    archivePrefix = "arXiv",
    primaryClass = "cond-mat.str-el",
    doi = "10.1146/annurev-conmatphys-040721-021029",
    journal = "Ann. Rev. Condensed Matter Phys.",
    volume = "14",
    pages = "57--82",
    year = "2023"
}

@article{Roumpedakis:2022aik,
    author = "Roumpedakis, Konstantinos and Seifnashri, Sahand and Shao, Shu-Heng",
    title = "{Higher Gauging and Non-invertible Condensation Defects}",
    eprint = "2204.02407",
    archivePrefix = "arXiv",
    primaryClass = "hep-th",
    reportNumber = "YITP-SB-2022-14",
    doi = "10.1007/s00220-023-04706-9",
    journal = "Commun. Math. Phys.",
    volume = "401",
    number = "3",
    pages = "3043--3107",
    year = "2023"
}

@article{Lu:2013jqa,
    author = "Lu, Yuan-Ming and Vishwanath, Ashvin",
    title = "{Classification and properties of symmetry-enriched topological phases: Chern-Simons approach with applications to Z$_2$ spin liquids}",
    eprint = "1302.2634",
    archivePrefix = "arXiv",
    primaryClass = "cond-mat.str-el",
    doi = "10.1103/PhysRevB.93.155121",
    journal = "Phys. Rev. B",
    volume = "93",
    number = "15",
    pages = "155121",
    year = "2016"
}

@article{Wen:1995qn,
    author = "Wen, Xiao-Gang",
    title = "{Topological orders and edge excitations in FQH states}",
    eprint = "cond-mat/9506066",
    archivePrefix = "arXiv",
    reportNumber = "PRINT-95-148 (MIT)",
    doi = "10.1080/00018739500101566",
    journal = "Adv. Phys.",
    volume = "44",
    number = "5",
    pages = "405--473",
    year = "1995"
}

@article{Delmastro:2019vnj,
    author = "Delmastro, Diego and Gomis, Jaume",
    title = "{Symmetries of Abelian Chern-Simons Theories and Arithmetic}",
    eprint = "1904.12884",
    archivePrefix = "arXiv",
    primaryClass = "hep-th",
    doi = "10.1007/JHEP03(2021)006",
    journal = "JHEP",
    volume = "03",
    pages = "006",
    year = "2021"
}

@article{Wang:2020nmz,
    author = "Wang, Liang and Wang, Zhenghan",
    title = "{In and around Abelian anyon models}",
    eprint = "2004.12048",
    archivePrefix = "arXiv",
    primaryClass = "math.QA",
    doi = "10.1088/1751-8121/abc6c0",
    journal = "J. Phys. A",
    volume = "53",
    number = "50",
    pages = "505203",
    year = "2020"
}

@article{Ma:2020svo,
    author = "Ma, Xiuqi and Shirley, Wilbur and Cheng, Meng and Levin, Michael and McGreevy, John and Chen, Xie",
    title = "{Fractonic order in infinite-component Chern-Simons gauge theories}",
    eprint = "2010.08917",
    archivePrefix = "arXiv",
    primaryClass = "cond-mat.str-el",
    doi = "10.1103/PhysRevB.105.195124",
    journal = "Phys. Rev. B",
    volume = "105",
    number = "19",
    pages = "195124",
    year = "2022"
}

@article{Aasen:2020nwm,
    author = "Aasen, David and Bulmash, Daniel and Prem, Abhinav and Slagle, Kevin and Williamson, Dominic J.",
    title = "{Topological defect networks for fractons of all types}",
    eprint = "2002.05166",
    archivePrefix = "arXiv",
    primaryClass = "cond-mat.str-el",
    doi = "10.1103/PhysRevResearch.2.043165",
    journal = "Phys. Rev. Res.",
    volume = "2",
    pages = "043165",
    year = "2020"
}

@article{Slagle:2018djb,
    author = "Slagle, Kevin and Aasen, David and Williamson, Dominic J.",
    title = "{Foliated field theory and string-membrane-net condensation picture of fracton order}",
    eprint = "1812.01613",
    archivePrefix = "arXiv",
    primaryClass = "cond-mat.str-el",
    doi = "10.21468/SciPostPhys.6.4.043",
    journal = "SciPost Phys.",
    volume = "6",
    pages = "043",
    year = "2019"
}

@article{Shirley:2019hcl,
    author = "Shirley, Wilbur and Slagle, Kevin and Chen, Xie",
    title = "{Twisted foliated fracton phases}",
    eprint = "1907.09048",
    archivePrefix = "arXiv",
    primaryClass = "cond-mat.str-el",
    doi = "10.1103/PhysRevB.102.115103",
    journal = "Phys. Rev. B",
    volume = "102",
    pages = "115103",
    year = "2020"
}

@article{Chamon:2005,
    author = "Chamon, Claudio",
    title = "{Quantum glassiness in strongly correlated clean systems: An example of topological overprotection}",
    doi = "10.1103/PhysRevLett.94.040402",
    journal = "Phys. Rev. Lett.",
    volume = "94",
    pages = "040402",
    year = "2005"
}

@article{Haah:2011,
    author = "Haah, Jeongwan",
    title = "{Local stabilizer codes in three dimensions without string logical operators}",
    eprint = "1101.1962",
    archivePrefix = "arXiv",
    primaryClass = "quant-ph",
    doi = "10.1103/PhysRevA.83.042330",
    journal = "Phys. Rev. A",
    volume = "83",
    pages = "042330",
    year = "2011"
}

@article{Vijay:2015,
    author = "Vijay, Sagar and Haah, Jeongwan and Fu, Liang",
    title = "{A new kind of topological quantum order: A dimensional hierarchy of quasiparticles built from stationary excitations}",
    eprint = "1505.02576",
    archivePrefix = "arXiv",
    primaryClass = "cond-mat.str-el",
    doi = "10.1103/PhysRevB.92.235136",
    journal = "Phys. Rev. B",
    volume = "92",
    pages = "235136",
    year = "2015"
}

@article{Vijay:2016,
    author = "Vijay, Sagar and Haah, Jeongwan and Fu, Liang",
    title = "{Fracton topological order, generalized lattice gauge theory, and duality}",
    eprint = "1603.04442",
    archivePrefix = "arXiv",
    primaryClass = "cond-mat.str-el",
    doi = "10.1103/PhysRevB.94.235157",
    journal = "Phys. Rev. B",
    volume = "94",
    pages = "235157",
    year = "2016"
}

@article{Ma:2017,
    author = "Ma, Han and Lake, Ethan and Chen, Xie and Hermele, Michael",
    title = "{Fracton topological order via coupled layers}",
    eprint = "1701.00747",
    archivePrefix = "arXiv",
    primaryClass = "cond-mat.str-el",
    doi = "10.1103/PhysRevB.95.245126",
    journal = "Phys. Rev. B",
    volume = "95",
    pages = "245126",
    year = "2017"
}

@article{Nandkishore:2019,
    author = "Nandkishore, Rahul M. and Hermele, Michael",
    title = "{Fractons}",
    doi = "10.1146/annurev-conmatphys-031218-013604",
    journal = "Annu. Rev. Condens. Matter Phys.",
    volume = "10",
    pages = "295--313",
    year = "2019"
}

@article{Pretko:2020,
    author = "Pretko, Michael and Chen, Xie and You, Yizhi",
    title = "{Fracton phases of matter}",
    eprint = "2001.01722",
    archivePrefix = "arXiv",
    primaryClass = "cond-mat.str-el",
    doi = "10.1142/S0217751X20300033",
    journal = "Int. J. Mod. Phys. A",
    volume = "35",
    pages = "2030003",
    year = "2020"
}

@article{Gromov:2024,
    author = "Gromov, Andrey and Radzihovsky, Leo",
    title = "{Colloquium: Fracton matter}",
    doi = "10.1103/RevModPhys.96.011001",
    journal = "Rev. Mod. Phys.",
    volume = "96",
    pages = "011001",
    year = "2024"
}

@article{Wall1963,
title = {Quadratic forms on finite groups, and related topics},
journal = {Topology},
volume = {2},
number = {4},
pages = {281-298},
year = {1963},
issn = {0040-9383},
doi = {https://doi.org/10.1016/0040-9383(63)90012-0},
url = {https://www.sciencedirect.com/science/article/pii/0040938363900120},
author = {C.T.C. Wall}
}

@article{Banks:2010zn,
    author = "Banks, Tom and Seiberg, Nathan",
    title = "{Symmetries and Strings in Field Theory and Gravity}",
    eprint = "1011.5120",
    archivePrefix = "arXiv",
    primaryClass = "hep-th",
    doi = "10.1103/PhysRevD.83.084019",
    journal = "Phys. Rev. D",
    volume = "83",
    pages = "084019",
    year = "2011"
}

@article{Brennan:2023mmt,
    author = "Brennan, T. Daniel and Hong, Sungwoo",
    title = "{Introduction to Generalized Global Symmetries in QFT and Particle Physics}",
    eprint = "2306.00912",
    archivePrefix = "arXiv",
    primaryClass = "hep-ph",
    month = "6",
    year = "2023"
}

@article{Kitaev:1997wr,
    author = "Kitaev, A. Yu.",
    title = "{Fault-tolerant quantum computation by anyons}",
    eprint = "quant-ph/9707021",
    archivePrefix = "arXiv",
    doi = "10.1016/S0003-4916(02)00018-0",
    journal = "Annals Phys.",
    volume = "303",
    pages = "2--30",
    year = "2003"
}

@article{Choi:2022zal,
    author = "Choi, Yichul and C{\'o}rdova, Clay and Hsin, Po-Shen and Lam, Ho Tat and Shao, Shu-Heng",
    title = "{Non-invertible Condensation, Duality, and Triality Defects in 3+1 Dimensions}",
    eprint = "2204.09025",
    archivePrefix = "arXiv",
    primaryClass = "hep-th",
    doi = "10.1007/s00220-023-04727-4",
    journal = "Commun. Math. Phys.",
    volume = "402",
    pages = "489--542",
    year = "2023"
}

@article{CordovaCostaHsin:2025,
    author = "C{\'o}rdova, Clay and Costa, Davi B. and Hsin, Po-Shen",
    title = "{Non-invertible symmetries in finite-group gauge theory}",
    eprint = "2407.07964",
    archivePrefix = "arXiv",
    primaryClass = "cond-mat.str-el",
    doi = "10.21468/SciPostPhys.18.1.019",
    journal = "SciPost Phys.",
    volume = "18",
    number = "1",
    pages = "019",
    year = "2025"
}

@article{CordovaCostaHsin:2024condensation,
    author = "C{\'o}rdova, Clay and Costa, Davi B. and Hsin, Po-Shen",
    title = "{Non-Invertible Symmetries as Condensation Defects in Finite-Group Gauge Theories}",
    eprint = "2412.16681",
    archivePrefix = "arXiv",
    primaryClass = "cond-mat.str-el",
    year = "2024"
}

@article{Yoshida:2017boundaries,
    author = "Yoshida, Beni",
    title = "{Gapped boundaries, group cohomology and fault-tolerant logical gates}",
    eprint = "1509.03626",
    archivePrefix = "arXiv",
    primaryClass = "cond-mat.str-el",
    doi = "10.1016/j.aop.2016.12.014",
    journal = "Annals Phys.",
    volume = "377",
    pages = "387--413",
    year = "2017"
}

@article{Zhao:2023strings,
    author = "Zhao, Jiaheng and Lou, Jia-Qi and Zhang, Zhi-Hao and Hung, Ling-Yan and Kong, Liang and Tian, Yin",
    title = "{String Condensations in 3+1D and Lagrangian Algebras}",
    eprint = "2208.07865",
    archivePrefix = "arXiv",
    primaryClass = "cond-mat.str-el",
    doi = "10.4310/ATMP.2023.v27.n2.a5",
    journal = "Adv. Theor. Math. Phys.",
    volume = "27",
    number = "2",
    pages = "583--622",
    year = "2023"
}

@article{Ji:2023boundaries,
    author = "Ji, Wenjie and Tantivasadakarn, Nathanan and Xu, Cenke",
    title = "{Boundary states of three dimensional topological order and the deconfined quantum critical point}",
    eprint = "2212.09754",
    archivePrefix = "arXiv",
    primaryClass = "cond-mat.str-el",
    doi = "10.21468/SciPostPhys.15.6.231",
    journal = "SciPost Phys.",
    volume = "15",
    number = "6",
    pages = "231",
    year = "2023"
}

@article{Luo:2023boundaries,
    author = "Luo, Zhu-Xi",
    title = "{Gapped boundaries of (3+1)-dimensional topological order}",
    eprint = "2212.09779",
    archivePrefix = "arXiv",
    primaryClass = "cond-mat.str-el",
    doi = "10.1103/PhysRevB.107.125425",
    journal = "Phys. Rev. B",
    volume = "107",
    number = "12",
    pages = "125425",
    year = "2023"
}

@article{Barkeshli:2014cna,
    author = "Barkeshli, Maissam and Bonderson, Parsa and Cheng, Meng and Wang, Zhenghan",
    title = "{Symmetry Fractionalization, Defects, and Gauging of Topological Phases}",
    eprint = "1410.4540",
    archivePrefix = "arXiv",
    primaryClass = "cond-mat.str-el",
    doi = "10.1103/PhysRevB.100.115147",
    journal = "Phys. Rev. B",
    volume = "100",
    number = "11",
    pages = "115147",
    year = "2019"
}

@article{Hsin21Foliated,
    title = {Comments on foliated gauge theories and dualities in 3+1d},
    pages = {032},
    author = {Hsin, Po-Shen and Slagle, Kevin},
    journal = {SciPost Phys.},
    volume = {11},
    year = {2021},
    publisher = {SciPost},
    doi = {10.21468/SciPostPhys.11.2.032},
    url = {https://scipost.org/10.21468/SciPostPhys.11.2.032}
}

@article{SlagleFoliated21,
  title = {Foliated Quantum Field Theory of Fracton Order},
  author = {Slagle, Kevin},
  journal = {Phys. Rev. Lett.},
  volume = {126},
  issue = {10},
  pages = {101603},
  numpages = {8},
  year = {2021},
  month = {Mar},
  publisher = {American Physical Society},
  doi = {10.1103/PhysRevLett.126.101603},
  url = {https://link.aps.org/doi/10.1103/PhysRevLett.126.101603}
}

@article{ShirleyFoliated18,
  title = {Fracton Models on General Three-Dimensional Manifolds},
  author = {Shirley, Wilbur and Slagle, Kevin and Wang, Zhenghan and Chen, Xie},
  journal = {Phys. Rev. X},
  volume = {8},
  issue = {3},
  pages = {031051},
  numpages = {13},
  year = {2018},
  month = {Aug},
  publisher = {American Physical Society},
  doi = {10.1103/PhysRevX.8.031051},
  url = {https://link.aps.org/doi/10.1103/PhysRevX.8.031051}
}

@article{li2024domain,
  title={Domain walls from SPT-sewing},
  author={Li, Yabo and Song, Zijian and Kubica, Aleksander and Kim, Isaac H},
  journal={arXiv preprint arXiv:2411.11967},
  year={2024}
}

@article{HybridFracton,
  title = {Hybrid fracton phases: Parent orders for liquid and nonliquid quantum phases},
  author = {Tantivasadakarn, Nathanan and Ji, Wenjie and Vijay, Sagar},
  journal = {Phys. Rev. B},
  volume = {103},
  issue = {24},
  pages = {245136},
  numpages = {27},
  year = {2021},
  month = {Jun},
  publisher = {American Physical Society},
  doi = {10.1103/PhysRevB.103.245136},
  url = {https://link.aps.org/doi/10.1103/PhysRevB.103.245136}
}

@article{Levin:2012gu,
    author = "Levin, Michael and Gu, Zheng-Cheng",
    title = "{Braiding statistics approach to symmetry-protected topological phases}",
    eprint = "1202.3120",
    archivePrefix = "arXiv",
    primaryClass = "cond-mat.str-el",
    doi = "10.1103/PhysRevB.86.115109",
    journal = "Phys. Rev. B",
    volume = "86",
    pages = "115109",
    year = "2012"
}

@article{Kong:2020defects,
    author = "Kong, Liang and Tian, Yin and Zhang, Zhi-Hao",
    title = "{Defects in the 3-dimensional toric code model form a braided fusion 2-category}",
    eprint = "2009.06564",
    archivePrefix = "arXiv",
    primaryClass = "cond-mat.str-el",
    doi = "10.1007/JHEP12(2020)078",
    journal = "JHEP",
    volume = "12",
    pages = "078",
    year = "2020"
}

@article{Barkeshli:2022wuz,
    author = "Barkeshli, Maissam and Chen, Yu-An and Huang, Sheng-Jie and Kobayashi, Ryohei and Tantivasadakarn, Nathanan and Zhu, Guanyu",
    title = "{Codimension-2 defects and higher symmetries in (3+1)D topological phases}",
    eprint = "2208.07367",
    archivePrefix = "arXiv",
    primaryClass = "cond-mat.str-el",
    doi = "10.21468/SciPostPhys.14.4.065",
    journal = "SciPost Phys.",
    volume = "14",
    number = "4",
    pages = "065",
    year = "2023"
}

@article{Else:2017yqj,
    author = "Else, Dominic V. and Nayak, Chetan",
    title = "{Cheshire charge in (3+1)-dimensional topological phases}",
    eprint = "1702.02148",
    archivePrefix = "arXiv",
    primaryClass = "cond-mat.str-el",
    doi = "10.1103/PhysRevB.96.045136",
    journal = "Phys. Rev. B",
    volume = "96",
    number = "4",
    pages = "045136",
    year = "2017"
}

@article{shirley2026algebraic,
  title={Algebraic theory of abelian fractons and beyond},
  author={Shirley, Wilbur and Wickenden, Evan and Yang, Bowen and Beaudry, Agn{\`e}s and Hermele, Michael},
  journal={arXiv preprint arXiv:2610.40596},
  year={2026}
}

@article{Hsin:2023ooo,
    author = "Hsin, Po-Shen and Luo, Zhu-Xi and Malladi, Ananth",
    title = "{Gapped interfaces in fracton models and foliated fields}",
    eprint = "2308.04489",
    archivePrefix = "arXiv",
    primaryClass = "cond-mat.str-el",
    doi = "10.1007/JHEP11(2023)089",
    journal = "JHEP",
    volume = "11",
    pages = "089",
    year = "2023"
}

@misc{drawio,
author = {JGraph},
month = {10},
title = {diagrams.net, draw.io},
url = {https://www.diagrams.net/},
year = {2021}
}

@article{Iqbal:2021rkn,
    author = "Iqbal, Nabil and McGreevy, John",
    title = "{Mean string field theory: Landau-Ginzburg theory for 1-form symmetries}",
    eprint = "2106.12610",
    archivePrefix = "arXiv",
    primaryClass = "hep-th",
    doi = "10.21468/SciPostPhys.13.5.114",
    journal = "SciPost Phys.",
    volume = "13",
    pages = "114",
    year = "2022"
}

@article{Kibble:1976sj,
    author = "Kibble, T. W. B.",
    title = "{Topology of Cosmic Domains and Strings}",
    reportNumber = "ICTP/75/5",
    doi = "10.1088/0305-4470/9/8/029",
    journal = "J. Phys. A",
    volume = "9",
    pages = "1387--1398",
    year = "1976"
}

@article{Hiramatsu:2013qaa,
    author = "Hiramatsu, Takashi and Kawasaki, Masahiro and Saikawa, Ken'ichi",
    title = "{On the estimation of gravitational wave spectrum from cosmic domain walls}",
    eprint = "1309.5001",
    archivePrefix = "arXiv",
    primaryClass = "astro-ph.CO",
    reportNumber = "ICRR-REPORT-659-2013-8, IPMU13-0182, YITP-13-87",
    doi = "10.1088/1475-7516/2014/02/031",
    journal = "JCAP",
    volume = "02",
    pages = "031",
    year = "2014"
}

@article{Auclair:2019wcv,
    author = "Auclair, Pierre and others",
    title = "{Probing the gravitational wave background from cosmic strings with LISA}",
    eprint = "1909.00819",
    archivePrefix = "arXiv",
    primaryClass = "astro-ph.CO",
    doi = "10.1088/1475-7516/2020/04/034",
    journal = "JCAP",
    volume = "04",
    pages = "034",
    year = "2020"
}

@article{Tantivasadakarn:2023zov,
    author = "Tantivasadakarn, Nathanan and Chen, Xie",
    title = "{String operators for Cheshire strings in topological phases}",
    eprint = "2307.03180",
    archivePrefix = "arXiv",
    primaryClass = "cond-mat.str-el",
    doi = "10.1103/PhysRevB.109.165149",
    journal = "Phys. Rev. B",
    volume = "109",
    number = "16",
    pages = "165149",
    year = "2024"
}

@article{Slagle:2017wrc,
    author = "Slagle, Kevin and Kim, Yong Baek",
    title = "{Quantum Field Theory of X-Cube Fracton Topological Order and Robust Degeneracy from Geometry}",
    eprint = "1708.04619",
    archivePrefix = "arXiv",
    primaryClass = "cond-mat.str-el",
    doi = "10.1103/PhysRevB.96.195139",
    journal = "Phys. Rev. B",
    volume = "96",
    number = "19",
    pages = "195139",
    year = "2017"
}

@article{Chen:2015gma,
    author = "Chen, Xiao and Tiwari, Apoorv and Ryu, Shinsei",
    title = "{Bulk-boundary correspondence in (3+1)-dimensional topological phases}",
    eprint = "1509.04266",
    archivePrefix = "arXiv",
    primaryClass = "cond-mat.str-el",
    doi = "10.1103/PhysRevB.94.045113",
    journal = "Phys. Rev. B",
    volume = "94",
    number = "4",
    pages = "045113",
    year = "2016",
    note = "[Addendum: Phys.Rev.B 94, 079903 (2016)]"
}

@article{Wang2018,
	author = {Wang, Hongyu and Li, Yingcheng and Hu, Yuting and Wan, Yidun},
	date = {2018/10/17},
	doi = {10.1007/JHEP10(2018)114},
	id = {Wang2018},
	isbn = {1029-8479},
	journal = {Journal of High Energy Physics},
	number = {10},
	pages = {114},
	title = {Gapped boundary theory of the twisted gauge theory model of three-dimensional topological orders},
	url = {https://doi.org/10.1007/JHEP10(2018)114},
	volume = {2018},
	year = {2018}}

@article{Bhardwaj25,
	title = {Gapped phases in (2+1)d with non-invertible symmetries: Part I},
	pages = {056},
	author = {Bhardwaj, Lakshya and Pajer, Daniel and Schäfer-Nameki, Sakura and Tiwari, Apoorv and Warman, Alison and Wu, Jingxiang},
	journal = {SciPost Phys.},
	volume = {19},
	year = {2025},
	publisher = {SciPost},
	doi = {10.21468/SciPostPhys.19.2.056},
	url = {https://scipost.org/10.21468/SciPostPhys.19.2.056}
}

@article{Bhardwaj:2023kri,
    author = "Bhardwaj, Lakshya and Bottini, Lea E. and Fraser-Taliente, Ludovic and Gladden, Liam and Gould, Dewi S. W. and Platschorre, Arthur and Tillim, Hannah",
    title = "{Lectures on generalized symmetries}",
    eprint = "2307.07547",
    archivePrefix = "arXiv",
    primaryClass = "hep-th",
    doi = "10.1016/j.physrep.2023.11.002",
    journal = "Phys. Rept.",
    volume = "1051",
    pages = "1--87",
    year = "2024"
}

@article{Pace:2026kgh,
    author = "Pace, Salvatore D. and Schafer-Nameki, Sakura and Zhang, Carolyn",
    title = "{The SymTFT and Quantum Phases of Matter}",
    eprint = "2611.21715",
    archivePrefix = "arXiv",
    primaryClass = "cond-mat.str-el",
    month = "11",
    year = "2026"
}

@article{Chen:2025GeneralizedLandau,
    author = "Chen, Xie",
    title = "{Essay: Generalized Landau Paradigm for Quantum Phases and Phase Transitions}",
    journal = "Phys. Rev. Lett.",
    volume = "135",
    pages = "250001",
    year = "2025",
    doi = "10.1103/tmvy-vsqd",
    eprint = "2511.19793",
    archivePrefix = "arXiv",
    primaryClass = "hep-th"
}

@inproceedings{Cordova2022,
    author = "Cordova, Clay and Dumitrescu, Thomas T. and Intriligator, Kenneth and Shao, Shu-Heng",
    title = "{Snowmass White Paper: Generalized Symmetries in Quantum Field Theory and Beyond}",
    booktitle = "{Snowmass 2021}",
    eprint = "2205.09545",
    archivePrefix = "arXiv",
    primaryClass = "hep-th",
    month = "5",
    year = "2022"
}

@article{Luo2024,
title = {Lecture notes on generalized symmetries and applications},
journal = {Physics Reports},
volume = {1065},
pages = {1-43},
year = {2024},
note = {Lecture notes on generalized symmetries and applications},
issn = {0370-1573},
doi = {https://doi.org/10.1016/j.physrep.2024.02.002},
url = {https://www.sciencedirect.com/science/article/pii/S0370157324000528},
author = {Ran Luo and Qing-Rui Wang and Yi-Nan Wang}
}

@article{Chen:2014zvm,
    author = "Chen, Xie and Lu, Yuan-Ming and Vishwanath, Ashvin",
    title = "{Symmetry-protected topological phases from decorated domain walls}",
    doi = "10.1038/ncomms4507",
    journal = "Nature Commun.",
    volume = "5",
    number = "1",
    pages = "3507",
    year = "2014"
}

@article{Moharramipour:2023dmh,
    author = "Moharramipour, Amin and Sehayek, Dan and Scaffidi, Thomas",
    title = "{Solvable models for 2+1D quantum critical points: Loop soups of 1+1D conformal field theories}",
    eprint = "2310.00037",
    archivePrefix = "arXiv",
    primaryClass = "cond-mat.str-el",
    doi = "10.21468/SciPostPhys.16.2.061",
    journal = "SciPost Phys.",
    volume = "16",
    number = "2",
    pages = "061",
    year = "2024"
}

@article{Wang:2017txt,
    author = "Wang, Chong and Nahum, Adam and Metlitski, Max A. and Xu, Cenke and Senthil, T.",
    title = "{Deconfined quantum critical points: symmetries and dualities}",
    eprint = "1703.02426",
    archivePrefix = "arXiv",
    primaryClass = "cond-mat.str-el",
    doi = "10.1103/PhysRevX.7.031051",
    journal = "Phys. Rev. X",
    volume = "7",
    number = "3",
    pages = "031051",
    year = "2017"
}

@article{PhysRevB.70.220403,
  title = {Deconfined quantum criticality and N\'eel order via dimer disorder},
  author = {Levin, Michael and Senthil, T.},
  journal = {Phys. Rev. B},
  volume = {70},
  issue = {22},
  pages = {220403(R)},
  numpages = {4},
  year = {2004},
  month = {Dec},
  publisher = {American Physical Society},
  doi = {10.1103/PhysRevB.70.220403},
  url = {https://link.aps.org/doi/10.1103/PhysRevB.70.220403}
}

@article{PhysRevLett.115.267203,
  title = {Emergent SO(5) Symmetry at the N\'eel to Valence-Bond-Solid Transition},
  author = {Nahum, Adam and Serna, P. and Chalker, J. T. and Ortu{\~n}o, M. and Somoza, A. M.},
  journal = {Phys. Rev. Lett.},
  volume = {115},
  issue = {26},
  pages = {267203},
  numpages = {5},
  year = {2015},
  month = {Dec},
  publisher = {American Physical Society},
  doi = {10.1103/PhysRevLett.115.267203},
  url = {https://link.aps.org/doi/10.1103/PhysRevLett.115.267203}
}

@article{Choi:2022jqy,
    author = "Choi, Yichul and Lam, Ho Tat and Shao, Shu-Heng",
    title = "{Noninvertible Global Symmetries in the Standard Model}",
    eprint = "2205.05086",
    archivePrefix = "arXiv",
    primaryClass = "hep-th",
    reportNumber = "YITP-SB-2022-21, MIT-CTP/5433",
    doi = "10.1103/PhysRevLett.129.161601",
    journal = "Phys. Rev. Lett.",
    volume = "129",
    number = "16",
    pages = "161601",
    year = "2022"
}

@article{Cordova:2022ieu,
    author = "Cordova, Clay and Ohmori, Kantaro",
    title = "{Noninvertible Chiral Symmetry and Exponential Hierarchies}",
    eprint = "2205.06243",
    archivePrefix = "arXiv",
    primaryClass = "hep-th",
    doi = "10.1103/PhysRevX.13.011034",
    journal = "Phys. Rev. X",
    volume = "13",
    number = "1",
    pages = "011034",
    year = "2023"
}

@article{Choi:2022fgx,
    author = "Choi, Yichul and Lam, Ho Tat and Shao, Shu-Heng",
    title = "{Non-invertible Gauss law and axions}",
    eprint = "2212.04499",
    archivePrefix = "arXiv",
    primaryClass = "hep-th",
    reportNumber = "MIT-CTP/5504, YITP-SB-2022-39",
    doi = "10.1007/JHEP09(2023)067",
    journal = "JHEP",
    volume = "09",
    pages = "067",
    year = "2023"
}

@article{Kitaev:2011dxc,
    author = "Kitaev, Alexei and Kong, Liang",
    title = "{Models for Gapped Boundaries and Domain Walls}",
    eprint = "1104.5047",
    archivePrefix = "arXiv",
    primaryClass = "cond-mat.str-el",
    doi = "10.1007/s00220-012-1500-5",
    journal = "Commun. Math. Phys.",
    volume = "313",
    number = "2",
    pages = "351--373",
    year = "2012"
}

@article{Kosterlitz:1973xp,
    author = "Kosterlitz, J. M. and Thouless, D. J.",
    title = "{Ordering, metastability and phase transitions in two-dimensional systems}",
    doi = "10.1088/0022-3719/6/7/010",
    journal = "J. Phys. C",
    volume = "6",
    pages = "1181--1203",
    year = "1973"
}

@article{Wang:2014xba,
    author = "Wang, Chenjie and Levin, Michael",
    title = "{Braiding statistics of loop excitations in three dimensions}",
    eprint = "1403.7437",
    archivePrefix = "arXiv",
    primaryClass = "cond-mat.str-el",
    doi = "10.1103/PhysRevLett.113.080403",
    journal = "Phys. Rev. Lett.",
    volume = "113",
    number = "8",
    pages = "080403",
    year = "2014"
}

@article{Hamma:2004ud,
    author = "Hamma, Alioscia and Zanardi, Paolo and Wen, Xiao Gang",
    title = "{String and membrane condensation on 3-D lattices}",
    eprint = "cond-mat/0411752",
    archivePrefix = "arXiv",
    doi = "10.1103/PhysRevB.72.035307",
    journal = "Phys. Rev. B",
    volume = "72",
    pages = "035307",
    year = "2005"
}

@article{Migdal:1983qrz,
    author = "Migdal, Alexander A.",
    title = "{Loop Equations and 1/N Expansion}",
    doi = "10.1016/0370-1573(83)90076-5",
    journal = "Phys. Rept.",
    volume = "102",
    pages = "199--290",
    year = "1983"
}

@article{Makeenko:1980vm,
    author = "Makeenko, Yu. and Migdal, Alexander A.",
    title = "{Quantum Chromodynamics as Dynamics of Loops}",
    reportNumber = "ITEP-23-1980",
    doi = "10.1016/0550-3213(81)90258-3",
    journal = "Sov. J. Nucl. Phys.",
    volume = "32",
    pages = "431",
    year = "1980"
}

@article{Polyakov:1980ca,
    author = "Polyakov, Alexander M.",
    title = "{Gauge Fields as Rings of Glue}",
    doi = "10.1016/0550-3213(80)90507-6",
    journal = "Nucl. Phys. B",
    volume = "164",
    pages = "171--188",
    year = "1980"
}

\end{document}